\documentclass[12pt]{article}

\usepackage{amsmath}
\usepackage{amssymb}
\usepackage{times}
\usepackage{graphicx}
\usepackage{xcolor}
\usepackage{booktabs}
\usepackage{microtype}
\usepackage[numbers,sort&compress]{natbib}
\usepackage[colorlinks=true,linkcolor=blue,citecolor=blue,urlcolor=blue]{hyperref}

\numberwithin{equation}{section}

\makeatletter
\renewcommand\section{\@startsection{section}{1}{\z@}%
  {-3.5ex \@plus -1.3ex \@minus -.7ex}{2.3ex \@plus .4ex \@minus .4ex}%
  {\normalfont\large\bfseries}}
\renewcommand\subsection{\@startsection{subsection}{2}{\z@}%
  {-2.3ex \@plus -1ex \@minus -.5ex}{1.2ex \@plus .3ex \@minus .3ex}%
  {\normalfont\normalsize\bfseries}}
\renewcommand\subsubsection{\@startsection{subsubsection}{3}{\z@}%
  {-2.3ex \@plus -1ex \@minus -.5ex}{1ex \@plus .2ex \@minus .2ex}%
  {\normalfont\normalsize\bfseries}}
\renewcommand\paragraph{\@startsection{paragraph}{4}{\z@}%
  {1.75ex \@plus 1ex \@minus .2ex}{-1em}%
  {\normalfont\normalsize\bfseries}}
\def\fnum@figure{\textbf{\figurename\nobreakspace\thefigure}}
\def\fnum@table{\textbf{\tablename\nobreakspace\thetable}}
\long\def\@makecaption#1#2{%
  \vskip\abovecaptionskip
  \sbox\@tempboxa{\small #1. #2}%
  \ifdim \wd\@tempboxa >\hsize
    \small #1. #2\par
  \else
    \global \@minipagefalse
    \hb@xt@\hsize{\hfil\box\@tempboxa\hfil}%
  \fi
  \vskip\belowcaptionskip}
\makeatother

\newcommand{\GN}{G}
\newcommand{\Lp}{L_\perp}
\newcommand{\Lt}{\tilde L}
\newcommand{\finf}{f_\infty}
\newcommand{\Il}{I_\ell}
\newcommand{\Gs}{\mathcal{G}}
\newcommand{\dd}{\mathrm{d}}
\newcommand{\rmR}{\mathcal{R}_\Sigma}
\newcommand{\Sbar}{\bar S}
\newcommand{\rt}{\tilde\rho}

\definecolor{previousrevisionred}{RGB}{255,0,0}
\newcommand{\rev}[1]{{\ifmmode\else\normalfont\mdseries\upshape\fi\color{previousrevisionred}#1}}

\newcommand{\revfive}[1]{{\ifmmode\else\normalfont\mdseries\upshape\fi\color{blue}#1}}
\definecolor{shortteal}{RGB}{0,125,125}
\newcommand{\revshort}[1]{{\ifmmode\else\normalfont\mdseries\upshape\fi\color{shortteal}#1}}

\begin{document}

\baselineskip 6mm
\renewcommand{\thefootnote}{\fnsymbol{footnote}}

\begin{titlepage}



\enlargethispage{1.5cm}
\vspace*{0.4cm}

\begin{center}
{\Large \bf RG flow of entanglement entropy to thermal entropy\\
in Gauss--Bonnet gravity\par}

\vskip 0.8cm
{Soumya Adhikari$^{a}$\footnote{e-mail : ssoumya.a012@gmail.com},
Bum-Hoon Lee$^{a,b}$\footnote{e-mail : bhl@sogang.ac.kr}
\ and Chanyong Park$^{c}$\footnote{e-mail : cyong21@gist.ac.kr}}

\vskip 0.8cm

{\it $^a\,$Department of Physics \& Center for Quantum Spacetime, Sogang University,\\
35 Baekbeom-ro, Mapo-gu, Seoul 04107, Republic of Korea} \\
{\it $^b\,$Department of Physics, Shanghai University,\\
99 Shangda Road, Baoshan District, Shanghai 200444, China} \\
{\it $^c\,$Department of Physics and Photon Science, Gwangju Institute of Science and Technology,\\
Gwangju 61005, Korea}\\
\end{center}

\thispagestyle{empty}

\vskip 0.8cm


\centerline{\bf ABSTRACT} \vskip 4mm
We study how the flow of the holographic entanglement entropy to the thermal entropy is modified in five-dimensional Gauss--Bonnet (GB) gravity, using the Jacobson--Myers functional in black holes with planar, spherical and hyperbolic horizons. In the planar black brane the intrinsic curvature of the horizon vanishes, so that the entanglement entropy of large regions approaches the Bekenstein--Hawking entropy, and the GB coupling enters only through the corrections to it. For the strip the first corrections are, for every coupling, a constant, given by a single quadrature, and a power-law remnant of the ground state, and all further corrections are exponentially small. For the ball the first correction is an area law, and a locality argument and the numerics show that its coefficient is half of the strip constant for every coupling. In the spherical black hole the curvature of the horizon does not vanish, and the entanglement entropy approaches the Wald entropy of the black hole, not its Bekenstein--Hawking entropy. In the hyperbolic brane the entangling surface is never negligible against the volume, so that the entanglement entropy approaches the thermal entropy only in the part that is linear in the width.

\end{titlepage}

\renewcommand{\thefootnote}{\arabic{footnote}}
\setcounter{footnote}{0}


\section{Introduction}
\label{sec:intro}

Entanglement entropy is a useful probe of the renormalization-group (RG)
structure of quantum field theories
\cite{Casini:2004bw,Casini:2012ei,Liu:2012eea}{, in particular of those}
with holographic duals
\cite{Maldacena:1997re,Gubser:1998bc,Witten:1998qj,Myers:2010xs,Myers:2010tj,Myers:2012ed,Liu:2013una}.
For a spatial
region $A$ of a conformal field theory (CFT) dual to Einstein gravity, the Ryu--Takayanagi (RT)
prescription \cite{RT,Ryu:2006ef,Hubeny:2007xt} {(see
\cite{Nishioka:2009un,Rangamani:2016dms} for reviews)} computes its entanglement entropy $S_A$ from the area of a bulk extremal
surface anchored on its boundary $\partial A$, and the size of $A$ plays the role of an
RG scale: small regions probe the short-distance entanglement across
$\partial A$, whereas large regions in a thermal state probe the horizon \cite{Ryu:2006ef,Hubeny:2012ry}.  This picture was analyzed quantitatively for thermal states
dual to planar anti-de Sitter (AdS) black holes in \cite{KP}. Defining, as in \cite{BNTU}, a renormalized entropy
$\Sbar=S_E-S_g$ by subtracting the ground-state entropy $S_g$ of the same region from the entropy $S_E$ of the thermal state,
they showed that in the UV $\Sbar$ obeys a first-law-like relation with an
entanglement temperature inversely proportional to the size of the region
\cite{BNTU,Blanco:2013joa,Allahbakhshi:2013rda,Wong:2013gua,Park:2015afa,Park:2015hcz}, while in the IR it flows to the thermal entropy of the region,
with corrections suppressed by powers of its size, for strips and balls
alike. {Universal crossovers between entanglement and thermal entropy
were proposed on general grounds in \cite{Swingle:2011np}, and analytic
results for the holographic entanglement entropy at finite temperature
were obtained in \cite{Fischler:2012ca,Erdmenger:2017pfh}.}

In this paper we ask how this RG flow is modified by higher-curvature
corrections in the bulk, which represent finite-coupling and finite-$N$
effects and, in particular, split the central charges $a\neq c$ of the dual
CFT \cite{Nojiri:1999mh,Blau:1999vz,Kats:2007mq,Buchel:2008vz}. Gauss--Bonnet (GB) gravity
\cite{Lovelock:1971yv,Zwiebach:1985uq} is the natural laboratory: its black holes
with planar, spherical and hyperbolic horizons are known in closed form
\cite{Boulware:1985wk,Wheeler:1985nh,Cai}, and its coupling $\lambda$ is confined to a narrow window by
causality and positivity of energy fluxes
\cite{BLMSY,BEMPSS,Hofman:2008ar,Buchel:2009tt,Hofman:2009ug,Camanho:2009vw}. Most
importantly, the RT area has to be replaced by the Jacobson--Myers (JM)
functional \cite{JM,HMS,dBKP}, as follows from the derivation of generalized
gravitational entropy \cite{LM,Dong}. Because the JM functional contains the
intrinsic curvature of the surface, every step of the Einstein-gravity
analysis --- the first integral for the strip, the shape of the vacuum
surface for the ball, the UV divergences and their subtraction --- has to be
reexamined.

Holographic entanglement entropy in GB gravity has been studied before. The JM functional and the universal terms of the entanglement entropy were discussed in \cite{HMS,dBKP,Hung:2011nu}, and its derivation from the generalized entropy, with the contribution of the conical singularity, in \cite{Fursaev:2006ih,Bhattacharyya:2013jma,Fursaev:2013fta,Bhattacharyya:2013gra,Camps:2013zua,Bhattacharyya:2014yga}. {The extremal surfaces of the JM functional and the conditions that select the physical one were examined in \cite{Erdmenger:2014tba}, and its renormalization by counterterms in \cite{Anastasiou:2021jcv}. For the strip, the JM functional was reduced in \cite{Myers:2012ed} to a one-dimensional problem with a conserved quantity, which also fixes the derivative of the entropy with respect to the width. These relations were used there to construct a $c$-function along holographic RG flows, and they are the starting point of our analysis of the strip. GB corrections to the entanglement entropy of AdS solitons and of charged dilatonic black holes were studied in \cite{Ogawa:2011fw,Kulaxizi:2012gy}.} The renormalized entanglement entropy of Liu and Mezei \cite{Liu:2012eea}, defined by derivatives of the entropy with respect to the size of the region and different from $\Sbar$, was introduced as a measure of the RG flow and studied in GB-corrected AdS solitons and black holes in \cite{Ishihara:2012jg}. The disk entropy of spherical GB black holes was studied in \cite{Sun:2016til,He:2016fiz}, and its entanglement plateau in \cite{CMP}. Other RG flows of the entanglement entropy were discussed in \cite{Kim:2014yca,Kim:2014qpa,Park:2018ebm,Narayanan:2018ilr,Park:2019pzo}. The entanglement temperature with the GB term was studied in \cite{Guo:2013aca,Pal:2015mda}. For a strip in GB gravity, the divergent area term was matched to the thermal entropy of Rindler space, with the cutoff surface read as a brane, in \cite{Giataganas:2019wkd}. {The IR volume law and the smooth UV--IR crossover in GB black holes were already established in \cite{Ishihara:2012jg}. In the membrane theory of entanglement dynamics the GB term drops out of the leading extensive entropy, and the corrections from the part of the surface between the horizon and the boundary were left open \cite{MV}. Our focus is the exact large-region expansion, the coupling dependence of its corrections, and the geometric conditions under which the thermal term dominates.}

Our question is how much of the picture of \cite{KP} stays exact in GB gravity, and where it changes. We carry out this analysis in five-dimensional GB gravity, for the strip and
the ball in the planar black brane studied in \cite{KP}, and for their
counterparts on curved horizons: the polar cap in the spherical black hole
and the strip in the hyperbolic black brane. 
\begin{itemize}
\item \emph{Planar black brane (strip and ball).} For both regions the
entanglement entropy flows in the IR to the thermal entropy of the region,
entropy density times volume. Since the planar horizon is flat, the
Gauss--Bonnet correction to the Wald entropy \cite{Wald:1993nt,Iyer:1994ys} vanishes there, and the
thermal entropy is just the Bekenstein--Hawking entropy \cite{Bekenstein:1973ur,Hawking:1975vcx},
$s=r_h^3/(4\GN L^3)$, where $r_h$ is the horizon radius, $\GN$ Newton's constant and $L$ the length scale of the action \eqref{eq:action}; it is independent of $\lambda$ at fixed $r_h$. The coupling
$\lambda$ enters only the corrections to this limit, that is, the UV remnant
of the ground-state subtraction and the subleading IR terms, which for the
ball are an area term and a term linear in its radius.
For Einstein gravity this structure is known
\cite{Fischler:2012ca,Liu:2013una,KuPe,Erdmenger:2017pfh,GOR}; we show that it persists for every $\lambda$, with
a $\lambda$-independent rate of approach to the horizon.
\item \emph{Curved horizons.} {The horizon-hugging solutions are elementary, and their approach rates depend on the GB coupling through $f'(r_h)$, twice the surface gravity, with $f$ the blackening function. The horizon contribution carries the explicitly curvature-corrected Wald entropy density, and the whole-sphere limit gives the Wald entropy of the black hole} \cite{Myers:1988ze,JM,JKM,Cai,Hung:2011nu}.
\item \emph{Features without planar counterpart.} In the spherical black hole an entanglement
plateau \cite{HMRT} appears for polar caps larger than a critical angle
$\theta_{\rm pl}$, which grows with $\lambda$ \cite{CMP}. For $\lambda=1/20$ and $9/100$ the connected
surfaces reach the antipode without folding back. On the hyperbolic
space $H^3$ the entangling surface is never negligible against the volume. We present this as a structural property of the hyperbolic boundary; the size of the wall contribution depends on the subtraction scheme, except in the entropy relative to the reference state of Sec.~\ref{sec:hyper}.
\end{itemize}

The paper is organized as follows. In Sec.~\ref{sec:planar} we introduce
the GB black holes and the JM functional, and study the strip and the ball
in the planar brane. Section~\ref{sec:sphere} treats the polar cap in the
spherical black hole and Sec.~\ref{sec:hyper} the strip in the hyperbolic
brane. We conclude in Sec.~\ref{sec:discussion}.

\section{Entanglement entropy in the planar Gauss--Bonnet brane}
\label{sec:planar}

\subsection{Gauss--Bonnet black holes and the Jacobson--Myers functional}
\label{sec:review}

We consider five-dimensional Gauss--Bonnet gravity with the
cosmological constant $-6/L^2$,
\begin{equation}
I=\frac{1}{16\pi \GN}\int \dd^5x\,\sqrt{-g}\left[\frac{12}{L^2}+R
+\frac{\lambda L^2}{2}\,\mathcal{X}_4\right],\qquad
\mathcal{X}_4=R^2-4R_{\mu\nu}R^{\mu\nu}+R_{\mu\nu\rho\sigma}R^{\mu\nu\rho\sigma},
\label{eq:action}
\end{equation}
where causality and positivity of energy fluxes in the dual CFT$_4$ restrict
the dimensionless coupling to $-\tfrac{7}{36}\le\lambda\le\tfrac{9}{100}$
\cite{BLMSY,BEMPSS,Buchel:2009tt,Hofman:2009ug} {(causality of graviton scattering constrains a finite $\lambda$ further \cite{Camanho:2014apa})}; we refer to this range as the causality window. The static black holes whose horizon sections have
constant curvature $k=0,\pm1$ are \cite{Cai}
\begin{equation}
\dd s^2=-f(r)\,\dd t^2+\frac{\dd r^2}{f(r)}+\frac{r^2}{L^2}\,\dd\Sigma_{3,k}^2\,,
\qquad
f(r)=kL^2+\frac{r^2}{L^2}\,
\frac{2X}{1+\sqrt{1-4\lambda X}}\,,
\label{eq:cai-general}
\end{equation}
where $f$ is the blackening function, $\dd\Sigma_{3,k}^2$ the unit metric on flat space, the sphere or
hyperbolic space, and $X\equiv1-mL^2/r^4$ carries the mass parameter $m$. For $k=\pm1$, $r$ and $f$ have the
dimension of length squared and $t$ is dimensionless; for $k=0$, $r$ is a length and $f$ is
dimensionless.
Asymptotically $f\to kL^2+\finf r^2/L^2$, with
\begin{equation}
\finf=\frac{2}{1+\sqrt{1-4\lambda}}\,,\qquad
\Lt=\frac{L}{\sqrt{\finf}}\,,
\label{eq:finf}
\end{equation}
so that the GB term shifts the AdS radius from $L$ to $\Lt$, which is smaller than $L$ for $\lambda>0$ and
larger for $\lambda<0$, and a standard boundary frame is reached by
$\tau=\sqrt\finf\,t$.

In this section we take $k=0$ and $\dd\Sigma_{3,0}^2=\dd\vec x^{\,2}$. The horizon is at $r=r_h$, with
$m=r_h^4/L^2$, and
\begin{equation}
X=1-\frac{r_h^4}{r^4}\,,\qquad
f'(r_h)=\frac{4r_h}{L^2}\,,\qquad
T={\frac{r_h}{\pi L^2\sqrt\finf}}\,,\qquad
s=\frac{1}{4\GN}\Big(\frac{r_h}{L}\Big)^3\,.
\label{eq:planar}
\end{equation}
The surface gravity {$f'(r_h)/2$} is independent of $\lambda$ {(the temperature
$T=f'(r_h)/(4\pi\sqrt\finf)$ is measured in the boundary frame
$\tau=\sqrt\finf\,t$ and depends on $\lambda$ only through this
normalization)}, and the Wald entropy
density $s$ per unit boundary coordinate volume is pure area, because its GB
correction is proportional to the intrinsic curvature of the horizon
section, which vanishes for $k=0$. Neither property survives for $k\neq0$
(Secs.~\ref{sec:sphere} and~\ref{sec:hyper}).

In GB gravity the entanglement entropy is obtained by extremizing, instead
of the area, the Jacobson--Myers functional \cite{JM,HMS,dBKP,LM,Dong} over
codimension-two surfaces $\Sigma$ anchored on the entangling surface,
\begin{equation}
S=\frac{1}{4\GN}\int_\Sigma\dd^3x\,\sqrt h\,
\Big(1+\lambda L^2\,\rmR\Big)\;+\;S_{\partial\Sigma}\,,
\label{eq:JM}
\end{equation}
where $\rmR$ is the intrinsic Ricci scalar of the induced metric $h$, and
$S_{\partial\Sigma}$ is a Gibbons--Hawking-like boundary term that lives at
the UV cutoff and drops out of all renormalized quantities below.
On a
Killing horizon \eqref{eq:JM} reduces to the Wald entropy
\cite{JM,JKM,Wald:1993nt,Iyer:1994ys}. For all the
regions considered in this paper the surface is described by a profile
$r(u)$, with $u$ a boundary coordinate ($x$, $\rho$, $\theta$ and $u$ in
Secs.~\ref{sec:strip}, \ref{sec:ball}, \ref{sec:sphere} and
\ref{sec:hyper}), and its induced metric $h$ is a warped product,
$\dd s_\Sigma^2=N(u)^2\,\dd u^2+\rt(u)^2\,\gamma_{ab}\,\dd x^a\dd x^b$.
Here $\dd s_\Sigma^2$ is the line element on $\Sigma$, $N\,\dd u$ the proper
length along the profile, and $\gamma_{ab}$ the metric of a two-dimensional
fibre of constant curvature $R_\gamma=0,\pm2$ (plane, unit sphere, unit
hyperbolic plane), with coordinates $x^a$ and warp factor $\rt(u)^2$. A prime
denotes $\dd/\dd u$.
{With
$\rmR=R_\gamma/\rt^{\,2}-4\rt''/(N^2\rt)+4\rt'N'/(N^3\rt)-2\rt'^2/(N^2\rt^{\,2})$,
the JM integrand per unit fibre volume can be written identically as}
\begin{equation}
\frac{\sqrt h}{\sqrt\gamma}\Big(1+\lambda L^2\rmR\Big)
=\rt^{\,2}N+\lambda L^2\Big(R_\gamma\,N+\frac{2\,\rt'^2}{N}\Big)
-4\lambda L^2\,\frac{\dd}{\dd u}\!\Big(\frac{\rt\,\rt'}{N}\Big)\,.
\label{eq:identity-general}
\end{equation}
The total derivative contributes only at the UV cutoff, like
$S_{\partial\Sigma}$. We drop it and use the reduced bulk Lagrangian
for the black hole ($m\neq0$) and for the $m=0$ solution alike, with
entanglement entropies $S_E$ and $S_g$. For $k=0,1$ the $m=0$ solution is the
vacuum, the ground state; for $k=-1$ it is a thermal state, and colder states
with $m<0$ exist (Sec.~\ref{sec:hyper}). This choice of scheme cancels in
every subtracted quantity. 
{Renormalization schemes
based on counterterms were developed for the holographic entanglement
entropy in \cite{Taylor:2016aoi} and for the JM functional in
\cite{Anastasiou:2021jcv}.}

Following \cite{BNTU,KP}, we characterize the flow by the renormalized entropy
\begin{equation}
\Sbar\;\equiv\;S_E-S_g\Big|_{\text{same region, same cutoff}}\,,
\label{eq:Sbar-def}
\end{equation}
the difference between the entanglement entropies of the thermal state and
of the ground state, which is UV finite and scheme independent. For
Einstein gravity it was shown in \cite{KP} that, as the region grows,
(a) the turning point of the extremal surface approaches the horizon, the
size of the region diverging logarithmically; (b) $\Sbar$ approaches the
thermal entropy of the region; and (c) {the corrections to this thermal
behaviour at finite size are, for a strip of width $\ell$, a constant and
the remnant $a_{UV}\,\ell^{-(d-2)}$ of the ground-state subtraction, which
is the finite part of the vacuum entropy fixed by scale invariance;} the next
correction {was} found numerically to fall off faster than
$\ell^{-(d-2)}$. {Here $d$ is the spacetime dimension of the boundary
theory, so that the bulk is $(d+1)$-dimensional.} We now
establish the GB versions of these statements at $d=4$.

\subsection{Strip geometry}
\label{sec:strip}

Consider the strip $-\ell/2\le x\le\ell/2$ ($x\equiv x_1$), extended over a large
length $\Lp$ in each transverse direction $x_2,x_3$ (area $\Lp^2$), and a bulk surface $r=r(x)$
on a constant-$t$ slice. \eqref{eq:JM} gives
\begin{equation}
S_E=\frac{\Lp^2}{4\GN}\int_{-\ell/2}^{\ell/2}\dd x\,\mathcal L\,,
\qquad
\mathcal L=\frac{r^2}{L^2}\,N+\frac{2\lambda\,r'^2}{N}\,,
\qquad
N^2=\frac{r^2}{L^2}+\frac{r'^2}{f(r)}\,.
\label{eq:s-reduced}
\end{equation}
{For $\lambda\neq0$ it is the strip functional obtained in
\cite{Myers:2012ed} for a warped geometry
$e^{2A(y)}\dd\vec x^{\,2}+\dd y^2$ with proper distance $y$, in the study of holographic RG
flows. The strip involves only the constant-$t$ slice of the black brane,
which is such a geometry with $e^{A}=r/L$ and $\dd y=\dd r/\sqrt f$, so
that $2\lambda L^2(\dd A/\dd y)^2=F$, where $F\equiv2\lambda L^2f/r^2$ tends to
$2\lambda\finf$ at large $r$.}

\paragraph{First integral and thermal limit.}
\label{sec:s-first}
\label{sec:s-IR}
Since $\mathcal L$ in \eqref{eq:s-reduced} has no explicit dependence on
$x$, the Hamiltonian $H=r'\,\partial\mathcal L/\partial r'-\mathcal L$ is
conserved along the surface. {This conserved quantity and its relation
to $\dd S/\dd\ell$ were obtained in \cite{Myers:2012ed}, where they define a
$c$-function, and we only quote them; the conserved quantity was also used for the mutual information in
the GB black brane in \cite{SST}. In terms of
$\Gs\equiv L^2N^2/r^2=1+L^2r'^2/(r^2f)\ge1$, which is equal to \textit{one} at the
turning point $r=r_0$ of the surface, where $r'=0$, and with $F=2\lambda L^2f/r^2$, the conservation of
$H$ is the algebraic first integral}
\begin{equation}
\;(1-F)\,\Gs+F=\Big(\frac{r_0}{r}\Big)^{3}\Gs^{3/2}\,,
\label{eq:s-cubic}
\end{equation}
{whose root with $\Gs\ge1$ is unique in the causality window, where
$-1/3\le F\le1/5$ outside the horizon. It gives the width of the strip,}
\begin{equation}
\ell(r_0)=2L\int_{r_0}^{\infty}
\frac{\dd r}{r\,\sqrt f\,\sqrt{\Gs-1}}\,,
\label{eq:s-ell}
\end{equation}
{and the derivative of the on-shell functional with respect to the
width, at fixed cutoff,}
\begin{equation}
{\;\frac{\dd S_E}{\dd\ell}=\frac{\Lp^2}{4\GN}\,\frac{r_0^3}{L^3}\;}
\label{eq:s-HJ}
\end{equation}
exactly, for every $\lambda$ {\cite{Myers:2012ed}}. {As $r_0\to r_h$
the integral \eqref{eq:s-ell} is dominated by the near-horizon region, where
$f\simeq f'(r_h)(r-r_h)$ and $\Gs-1\simeq6(r-r_0)/r_0$ are both independent of
$\lambda$, so that}
\begin{equation}
\ell\simeq-\frac{L^2}{\sqrt6\,r_h}\,\log\Big(1-\frac{r_h}{r_0}\Big)+\dots
\qquad\Longleftrightarrow\qquad
1-\frac{r_h}{r_0}\sim e^{-\sqrt6\,r_h\ell/L^2}\,.
\label{eq:s-log}
\end{equation}
At $\lambda=0$ this is the log law of \cite{Tonni:2010pv,Fischler:2012ca,KP,Liu:2013una,KuPe}; its rate does not depend on
$\lambda$.
By \eqref{eq:s-HJ} the entropy then grows linearly,
{$S_E\to s\,\Lp^2\ell$, which is the thermal entropy of the strip, with
the entropy density $s$ of \eqref{eq:planar}.} In this limit the surface consists of a
horizon-hugging part, which lies along the horizon, and of two walls, which
rise from the horizon to the boundary at the two edges of the strip. On the
part that hugs the flat horizon the intrinsic curvature vanishes, and the JM
correction in \eqref{eq:s-reduced} switches off. The leading IR term is
therefore insensitive to the GB coupling. Because the planar horizon is flat, the
GB correction to the Wald entropy vanishes, and the thermal entropy reached here
is the Bekenstein--Hawking entropy $s\Lp^2\ell$, with the pure-area density $s$ of
\eqref{eq:planar}, for every $\lambda$. In the planar brane the IR entanglement
entropy of the strip, and likewise of the ball (Sec.~\ref{sec:ball}), thus matches
the Bekenstein--Hawking entropy, whereas on the curved horizons of
Secs.~\ref{sec:sphere} and~\ref{sec:hyper} the horizon-hugging part carries the
Wald entropy density, which differs from the Bekenstein--Hawking density by the
curvature correction of the horizon.

\paragraph{Quantum corrections.}
\label{sec:s-corrections}
\label{sec:s-ground}
The GB coupling enters the corrections to this thermal term, called quantum
corrections in \cite{KP}. {The
first one comes from the reference state,} the vacuum $m=0$: pure AdS of
radius $\Lt$, with $f=\finf r^2/L^2$ and $F=2\lambda\finf$. We denote by $r_*(\ell)$
the turning point of the vacuum surface anchored on the same strip, not to be
confused with the turning point $r_0(\ell)$ in the black brane. By scale
invariance \eqref{eq:s-cubic} then depends only on $\xi=r_*/r$, and
\eqref{eq:s-ell} becomes
\begin{equation}
\ell=\frac{2L^2}{\sqrt\finf\,r_*}\,\Il(\lambda)\,,\qquad
\Il(\lambda)\equiv\int_0^1\frac{\dd\xi}{\sqrt{\Gs(\xi)-1}}\,,\qquad
\Il(0)=\frac{\sqrt\pi\,\Gamma(\tfrac23)}{6\,\Gamma(\tfrac76)}\simeq0.4312\,,
\label{eq:s-ellgs}
\end{equation}
with $\Il(\lambda)=\Il(0)\,(1+2\lambda)+\mathcal O(\lambda^2)$ \cite{Guo:2013aca}. Applying
\eqref{eq:s-HJ} to the vacuum,
$\dd S_g/\dd\ell=\frac{\Lp^2}{4\GN}\,r_*^3/L^3\propto\ell^{-3}$, and
integrating gives the ground-state entropy directly,
\begin{equation}
S_g=S_{\rm div}-\frac{a_{UV}}{\ell^2}\,,
\qquad\quad
{\;a_{UV}=\frac{\Lp^2\Lt^3}{\GN}\,\Il(\lambda)^3\,.}
\label{eq:s-auv}
\end{equation}
Here $S_{\rm div}=\frac{\Lp^2\Lt^3}{4\GN\epsilon^2}(1+2\lambda\finf)$ is
the $\ell$-independent area-law divergence for a cutoff at
$r=r_\epsilon\equiv\Lt L/\epsilon$, with $\epsilon$ the short-distance
cutoff of the boundary theory; its coefficient depends on the scheme. The GB vacuum strip, with this cubic and the width integral, was studied in
\cite{Myers:2012ed,dBKP,Guo:2013aca}; its finite term was given for every $\lambda$, with a further integral, in
\cite{Myers:2012ed}, and to first order in $\lambda$ also in \cite{TV};
at $\lambda=0$, \eqref{eq:s-auv} is the result of
\cite{Ryu:2006ef,KP} at $d=4$. To first order in $\lambda$, $a_{UV}$ is
the Einstein value with $L\to\Lt$ multiplied by $1+6\lambda$: beyond this
trivial replacement, a
positive (negative) GB coupling enhances (depletes) the short-distance
correlations across the entangling surface.

\leavevmode{For the renormalized entropy \eqref{eq:Sbar-def} the relation
\eqref{eq:s-HJ} gives
$\dd\Sbar/\dd\ell=\frac{\Lp^2}{4\GN L^3}\big(r_0^3(\ell)-r_*^3(\ell)\big)$,
and with \eqref{eq:s-log}, \eqref{eq:s-auv} and an integration constant
$a_0(\lambda)$, the contribution of the two walls,}
\begin{equation}
{\;\Sbar(\ell)=\frac{\Lp^2 r_h^3}{4\GN L^3}\,\ell+a_0(\lambda)
+\frac{a_{UV}}{\ell^2}
+\mathcal O\big(e^{-\sqrt6\,r_h\ell/L^2}\big)\,.}
\label{eq:s-expansion}
\end{equation}
The $\ell^{-2}$ term is entirely fixed by the ground state, and there is no
other power-law correction. For Einstein gravity this structure, with an exponentially small remainder,
was found in \cite{Fischler:2012ca,KuPe,Erdmenger:2017pfh} (see also \cite{Liu:2013una,SGS}; numerically in \cite{KP});
\eqref{eq:s-expansion} extends it to every $\lambda$.

\leavevmode{The constant $a_0(\lambda)$ is given exactly by one quadrature for
every $\lambda$. We set $r_h=L=1$ and denote by a hat the entropies measured in
units of the prefactor of the reduced functional, here $\Lp^2/4\GN$ in
\eqref{eq:s-reduced}: $\hat\Sbar\equiv4\GN\Sbar/\Lp^2$, and likewise
$\hat S_E$, $\hat a_0$ and $\hat a_{UV}=4\Il^3/\finf^{3/2}$. The Legendre
transform of the first integral gives
$\hat S_E=r_0^3\,\ell+2\int_{r_0}^{r_\epsilon}p\,\dd r$,} where $p=\partial\mathcal L/\partial r'$ is the momentum conjugate to $r$. For $r_0\to r_h$ the first term differs from $\ell$ only by $(r_0^3-1)\ell$, which vanishes because $\ell$ grows logarithmically by \eqref{eq:s-log}. Using $r'^2=r^2f(\Gs-1)$ and the cubic \eqref{eq:s-cubic} at $r_0=r_h=1$, the momentum on this limiting surface is
\begin{equation}
p(r)=\sqrt{\frac{f(\Gs-1)}{\Gs}}\left[\frac{r^2}{f}+4\lambda-2\lambda\,\frac{\Gs-1}{\Gs}\right],
\qquad
(1-F)\,\Gs+F=\frac{\Gs^{3/2}}{r^3}\,,
\label{eq:a0-p}
\end{equation}
with $\Gs\ge1$ the unique root. At large $r$ the momentum grows as $p\simeq\hat c\,r$ with $\hat c=(1+2\lambda\finf)/\sqrt\finf$, and the cutoff term $S_{\rm div}$ removes exactly this growth.

In the scheme of Sec.~\ref{sec:review} we obtain
\begin{equation}
\hat a_0(\lambda)=2\int_1^\infty\dd r\,\big[p(r)-\hat c\,r\big]-\hat c\,.
\label{eq:a0-quad}
\end{equation}
For Einstein gravity $p=\sqrt{r^2+1/(r^2+1)}$ and $\hat c=1$, which gives $\hat a_0(0)=-0.6659$, in agreement with the constant of
\cite{Fischler:2012ca,KuPe,Erdmenger:2017pfh}. For $\lambda\neq0$ we evaluated \eqref{eq:a0-quad} numerically and obtained $-0.915$, $-0.801$, $-0.414$ and $-0.191$ for $\lambda=9/100$, $1/20$, $-1/10$ and $-7/36$. {To first order in $\lambda$ the cubic is solved perturbatively, and \eqref{eq:a0-quad} gives $\hat a_0\simeq-0.666-2.634\,\lambda$.}

\begin{figure}[ht]
\centering
\includegraphics[width=0.49\textwidth]{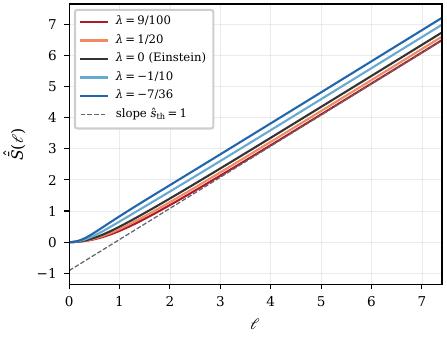}\hfill
\includegraphics[width=0.49\textwidth]{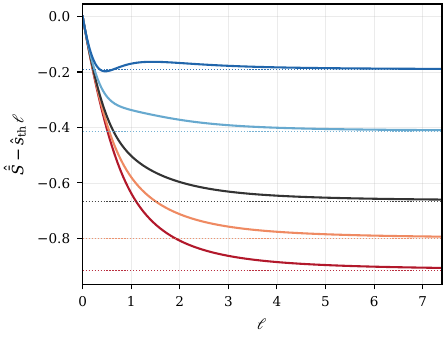}
\caption{Left: rescaled renormalized entropy of the strip,
$\hat\Sbar(\ell)\equiv4\GN\Sbar/\Lp^2$ with $\Sbar=S_E-S_g$
(units $r_h=L=1$); all couplings approach the same
thermal slope $\hat s_{\rm th}\equiv4\GN s=1$ (dashed: $\ell+\hat a_0(9/100)$, the asymptote of the
$\lambda=9/100$ curve). Right, with the same colours:
$\hat\Sbar-\hat s_{\rm th}\ell$, which approaches the plateau
$\hat a_0(\lambda)$ (dotted, from \eqref{eq:a0-quad}) as $\hat a_{UV}/\ell^2$, with an exponentially small
remainder, as predicted by \eqref{eq:s-expansion}; for $\lambda=-7/36$ the curve first dips below its plateau,
near $\ell\simeq0.45$.}
\label{fig:s-sbar}
\end{figure}

\paragraph{Numerical results.}
\label{sec:s-numerics}
In these units the thermal entropy density $4\GN s$ is equal to one, and \eqref{eq:s-expansion} reads $\hat\Sbar=\ell+\hat a_0+\hat a_{UV}/\ell^2+\dots$. Figure~\ref{fig:s-sbar} confirms the picture above. For every coupling in the causality window, the thermal slope is reached and $\hat\Sbar-\ell$ approaches the constant $\hat a_0(\lambda)$ {as $\hat a_{UV}/\ell^2$, the remainder $\hat\Sbar-\ell-\hat a_0-\hat a_{UV}/\ell^2$ being exponentially small}, while the IR log slope of \eqref{eq:s-log} agrees with $1/\sqrt6$. {The constants extracted from the numerical surfaces agree with the quadrature \eqref{eq:a0-quad} at the digits quoted.} Like $\hat a_{UV}(\lambda)$, which is fixed by the ground state alone, the constant $|\hat a_0|$ grows with $\lambda$, but their ratio is not constant: it lies between $1.5$ and $2.1$.

\subsection{Ball geometry}
\label{sec:ball}

For the ball $\rho\le R$ of radius $R$, with
$\dd\vec x^{\,2}=\dd\rho^2+\rho^2\dd\Omega_2^2$, the surface $r=r(\rho)$ has
the induced metric $N^2\dd\rho^2+\rt^{\,2}\dd\Omega_2^2$ with
$N^2=r^2/L^2+r'^2/f$ and $\rt=r\rho/L$. The fibre is now curved and \eqref{eq:JM} gives
\begin{equation}
S_E=\frac{\pi}{\GN}\int\dd\rho\;\mathcal L\,,\qquad
\mathcal L=\rt^{\,2}N+2\lambda L^2\Big(N+\frac{\rt'^2}{N}\Big)\,,
\label{eq:b-reduced}
\end{equation}
where the term $2\lambda L^2N$, absent for the strip, is due to the
curvature of the unit sphere $\dd\Omega_2^2$. 

\paragraph{The $\lambda$-exact cap.}
\label{sec:b-cap}
The extremal surface closes off smoothly on the axis $\rho=0$, at its turning
point ${r=r_0}$; we call its part near the axis the cap.
Regularity there requires
$r(\rho)=r_0+\tfrac12c_2\rho^2+\mathcal O(\rho^4)$ with a cap coefficient
$c_2$, which is the square-root
behavior $\rho\simeq\sqrt{2/c_2}\,(r-r_0)^{1/2}$ found in \cite{KP}. The GB ball in the planar brane was
solved numerically in \cite{Ishihara:2012jg}, where a quadratic tip was also found for the GB soliton.
We call a result $\lambda$-exact if it holds for every $\lambda$ in the form
that it has in Einstein gravity, with $\lambda$ entering at most through the
blackening function $f$. The cap coefficient is $\lambda$-exact in this sense.
To show this, we substitute $r=r_0+\tfrac12c_2\rho^2$, $r'=c_2\rho$, $r''=c_2$ into the
Euler--Lagrange equation of \eqref{eq:b-reduced} for a \emph{generic}
blackening function $f(r)$ and expand in $\rho$. The
$\mathcal O(\rho^0)$ and $\mathcal O(\rho)$ coefficients vanish
identically, and the $\mathcal O(\rho^2)$ coefficient gives, in units $L=1$ and with $f_0\equiv f(r_0)$,
\begin{equation}
6\lambda c_2^3-18\lambda f_0r_0c_2^2
+\big(12\lambda f_0^2r_0^2+3f_0r_0^4\big)c_2-3f_0^2r_0^5=0\,,
\end{equation}
which factorizes as
$3\,(c_2-r_0f_0)\big(2\lambda c_2^2-4\lambda f_0r_0c_2+f_0r_0^4\big)=0$, that is, with $L$ restored,
\begin{equation}
\Big(c_2-\frac{r_0f_0}{L^2}\Big)
\Big(2\lambda L^2c_2^2-4\lambda f_0r_0\,c_2+\frac{f_0r_0^4}{L^4}\Big)=0\,.
\label{eq:b-c2cubic}
\end{equation}
Remarkably $f'(r_0)$ drops out, and the GB
coupling appears only in the quadratic factor, whose roots are complex for
$\lambda>0$ (discriminant $8\lambda f_0r_0^4(F(r_0)-1)$ in units $L=1$, with
$F=2\lambda f/r^2<1$ throughout the window) and real for $\lambda<0$. The latter do
not describe boundary-anchored surfaces: along them the coefficient of $r''$,
$\partial^2\mathcal L/\partial r'^2$, is negative from the axis on, so that the Legendre condition
$\partial^2\mathcal L/\partial r'^2>0$ fails, and the surface terminates at a
degenerate point of the equation or falls into the horizon. The physical cap coefficient is therefore the
Einstein one for every $\lambda$,
\begin{equation}
{\;c_2=\frac{r_0f(r_0)}{L^2}\,.}
\label{eq:b-c2}
\end{equation}
Near the horizon $c_2\simeq\frac{4r_h^2}{L^4}(r_0-r_h)$, so that the cap
flattens as $r_0\to r_h$. Along the strip surfaces of Sec.~\ref{sec:strip} the Legendre condition holds
everywhere: for \eqref{eq:s-reduced}, $\partial^2\mathcal L/\partial r'^2$ is the positive factor
$r^4/(L^4fN^5)$ times $(r^2/L^2)(1+2F)+(r'^2/f)(1-F)$, which is positive because $-1/3\le F\le1/5$. A Legendre test of the vacuum strip at first order in $\lambda$ gave
$\lambda<1/12$ \cite{PalRath}; the exact functional is not restricted in this way, and our strip surfaces at
$\lambda=9/100$ obey the condition.

\paragraph{Thermal limit and ground state.}
\label{sec:b-ground}
\leavevmode{The next two ingredients are as in Einstein gravity. First, as}
$r_0\to r_h$ the flattened cap lies along the horizon, $r\simeq r_h$,
over a region $\rho\le\rho_x$ that grows with $R$, where $\rho_x$ denotes the radius at which the surface leaves the horizon ($r-r_h\sim r_h$). There the induced metric
is flat{, so that this part of the surface carries the thermal entropy
$\tfrac{4\pi}{3}\rho_x^3\,s$ of a ball of radius $\rho_x$, up
to relative corrections of order $L^2/(r_h\rho_x)$: as} in \cite{KP}, the IR
entanglement entropy is thermalized from the center outwards, and this is
insensitive to $\lambda$. {Second, the ground-state surface is the
hemisphere $z^2+\rho^2=R^2$, with $z=\Lt L/r$. It remains an exact extremum
of the JM functional for every $\lambda$, because} it is the bifurcation
surface of a Killing horizon of pure AdS \cite{CHM,HMS}, which extremizes any
covariant entropy functional. Its induced metric is $H^3$ of
radius $\Lt$, {and with} a UV cutoff $z\ge\epsilon$
\begin{equation}
S_g=\frac{\pi\Lt^3}{\GN}\left[(1+2\lambda\finf)\frac{R^2}{2\epsilon^2}
-(1-6\lambda\finf)\,\frac12\log\frac{2R}{\epsilon}
-\frac{1+2\lambda\finf}{4}+\mathcal O(\epsilon^2)\right].
\label{eq:b-Sgexp}
\end{equation}
The coefficient of the universal logarithm, $1-6\lambda\finf$, is the
$A$-type anomaly combination of the dual CFT$_4$
\cite{Solodukhin:2008dh,Myers:2010tj,HMS,dBKP}, whereas
the coefficient of the area term depends on the scheme, as for the strip.

\paragraph{First correction: the single-wall relation.}
\label{sec:b-numerics}
We set $r_h=L=1$ and measure the entropies of the ball in units of $\pi/\GN$, the prefactor of \eqref{eq:b-reduced},
{$\hat\Sbar(R)\equiv\GN\Sbar(R)/\pi$,}
so that the thermal entropy of the ball is $R^3/3$. The numerical
surfaces show for every $\lambda$ the volume law $\hat\Sbar\to R^3/3$, as in \cite{KP}, and the
logarithmic approach of the turning point to the horizon found for Einstein gravity in \cite{Liu:2013una}, with half of the strip coefficient,
\begin{equation}
R\simeq-\frac{L^2}{2\sqrt6\,r_h}\log\Big(1-\frac{r_h}{r_0}\Big)
+\frac{L^2}{\sqrt6\,r_h}\log\frac{r_hR}{L^2}+\mathrm{const}\,,
\label{eq:b-log}
\end{equation}
because the radius of the ball counts a single wall of the surface, whereas the width of the strip spans two. The second logarithm follows from the horizon-hugging profile
\begin{equation}
r-r_h=(r_0-r_h)\Big[\frac{\sinh(\sqrt6\,r_h\rho/L^2)}{\sqrt6\,r_h\rho/L^2}\Big]^2,
\label{eq:b-hugging}
\end{equation}
the exact solution of the equation linearized about the horizon, which is the same for every $\lambda$
(Sec.~\ref{sec:sph-IR}) and at $\lambda=0$ is the profile of \cite{Liu:2013una}.

\leavevmode{The leading correction to the volume law is}
an area law, the counterpart of the strip constant $a_0$, and its coefficient is half of that constant for
every $\lambda$,
\begin{equation}
\hat\Sbar(R)=\frac{R^3}{3}+\hat\beta_2R^2+\hat\beta_1R
+\frac{\Lt^3}{2}(1-6\lambda\finf)\log(2R)+\dots\,,
\qquad
{\;\hat\beta_2\simeq\tfrac12\,\hat a_0\,,}
\label{eq:b-wall}
\end{equation}
where the logarithm is the one that the ground-state subtraction leaves in $\hat\Sbar$ by \eqref{eq:b-Sgexp}. We call $\hat\beta_2\simeq\tfrac12\hat a_0$ the single-wall relation: the surface of the ball has one wall, that of the strip two. Fitted with this form plus a constant and inverse powers of $R$, the numerical surfaces up to $R=40$ give $\hat\beta_2=\tfrac12\hat a_0$ to better than $10^{-6}$ across the causality window, and $\hat\beta_1=0.130$, $-0.090$, $-0.359$, $-0.881$, $-1.361$ for $\lambda=9/100$, $1/20$, $0$, $-1/10$, $-7/36$. The linear term cannot be dropped: at $\lambda=-7/36$ it exceeds the area term up to $R\simeq14$.

The relation has a simple reason. Near the horizon, the surface of the ball is made of a wall whose thickness is set by the thermal length $L^2/r_h$ (see \eqref{eq:s-log}), which is much smaller than the radius $R$ of the entangling sphere. On the scale of the wall, the surface is therefore half of the planar strip surface cut at its symmetry plane, and the curvature of the sphere corrects it only at relative order $L^2/(r_hR)$, the origin of the linear term in \eqref{eq:b-wall}. By the Hamilton--Jacobi relation \eqref{eq:s-HJ}, the entropy of the strip is $s\Lp^2\ell$ plus the constant $a_0$, which is the sum of the contributions of its two identical walls. Each wall carries $a_0/(2\Lp^2)$ per unit transverse area, $\hat a_0/(8\GN)$ at $r_h=L=1$, and the entangling sphere has coordinate area $4\pi R^2$, which gives \eqref{eq:b-wall}. For Einstein gravity the relation is known: with the same subtraction, the leading correction for a sphere is given by the same integral as the strip constant \cite{GOR}, and the near-boundary part of a large sphere is the half-strip surface \cite{Liu:2013una}; a shape-dependent coefficient had been expected in \cite{Fischler:2012ca,KuPe}, and at large $d$ the area coefficient was related to the strip constant per wall in \cite{JJ}. What we add is its validity for the JM functional at every $\lambda$ in the window, which rests on the locality argument and on the numerics, where it holds to $10^{-6}$; the quadrature \eqref{eq:a0-quad}, evaluated numerically for $\lambda\neq0$, fixes the strip constant.
\section{Polar cap in the spherical Gauss--Bonnet black hole}
\label{sec:sphere}

\paragraph{Setup.}
\label{sec:sph-setup}

For $k=+1$ the Cai solution \eqref{eq:cai-general} reads
\begin{equation}
\dd s^2=-f\,\dd t^2+\frac{\dd r^2}{f}
+\frac{r^2}{L^2}\Big(\dd\theta^2+\sin^2\!\theta\,\dd\Omega_2^2\Big)\,,
\qquad
f=L^2+\frac{r^2}{L^2}\,\frac{2X}{1+\sqrt{1-4\lambda X}}\,,
\label{eq:sph-metric}
\end{equation}
with $X=1-mL^2/r^4$ as before and $\theta\in[0,\pi]$ the polar angle on the unit three-sphere $S^3$. (Since $r$ is now a length squared, $r_h=aL$ stands for $r_h/L^2=a$, and $r_h\gg L$ for $r_h\gg L^2$.) For $m=0$ this is global GB--AdS,
$f=L^2+\finf r^2/L^2${, whose constant-$t$ slice is $H^4$ of radius
$\Lt$,} and the dual
CFT$_4$ lives on $\mathbb R\times S^3$. The horizon $f(r_h)=0$ fixes
\begin{equation}
m=\frac{r_h^4+L^4r_h^2+\lambda L^8}{L^2}\,,\qquad
f'(r_h)=\frac{2r_h\,(2r_h^2+L^4)}{L^2\,(r_h^2+2\lambda L^4)}\,,
\label{eq:sph-horizon}
\end{equation}
so that, in contrast to \eqref{eq:planar}, $f'(r_h)$, twice the surface gravity, depends
on $\lambda$, and so does the temperature $T=f'(r_h)/(4\pi\sqrt\finf)$; for $r_h\gg L$, $f'(r_h)\to4r_h/L^2$. The horizon section is a round $S^3$ of radius $r_h/L$ with
intrinsic curvature $6L^2/r_h^2$, and the JM/Wald entropy carries the
curvature correction \cite{Myers:1988ze,JM,JKM,Cai}
\begin{equation}
S_{\rm th}=\frac{2\pi^2}{4\GN}\Big(\frac{r_h}{L}\Big)^3
\Big(1+\frac{6\lambda L^4}{r_h^2}\Big)\,,\qquad
\hat S_{\rm th}\equiv\frac{\GN S_{\rm th}}{\pi}=\frac{\pi r_h^3}{2L^3}
\Big(1+\frac{6\lambda L^4}{r_h^2}\Big)\,.
\label{eq:sph-Sth}
\end{equation}
The prefactor is the Bekenstein--Hawking (area) entropy of the horizon,
{$\hat S_{\rm BH}\equiv\GN S_{\rm BH}/\pi=\pi r_h^3/(2L^3)$:} for
$\lambda\neq0$ the thermal entropy $S_{\rm th}$ of the black hole is not its area
entropy. For $\lambda<0$ the bracket turns negative for
$r_h^2<6|\lambda|L^4$ --- the well-known small-black-hole pathology of
negative-$\lambda$ GB gravity \cite{Cvetic:2001bk,Clunan:2004tb}; at $r_h=L$ the bracket is $1+6\lambda$, negative for $\lambda<-1/6$, which among our couplings
is the case for $\lambda=-7/36$, and we exclude that point from the plateau analysis below.

The natural entangling region is the polar cap $\theta\le\theta_0$ --- the
``disk'' of the boundary three-sphere. For the bulk surface
$t=\mathrm{const}$, $r=r(\theta)$ the induced metric is again an
$S^2$-warped product, {$N^2\dd\theta^2+\rt^{\,2}\dd\Omega_2^2$ with
$N^2=r^2/L^2+r'^2/f$ and $\rt=r\sin\theta/L$, so that
\eqref{eq:JM} gives}
\begin{equation}
S_E=\frac{\pi}{\GN}\int\dd\theta\,\mathcal L\,,\qquad
\mathcal L=\rt^{\,2}N+2\lambda L^2\Big(N+\frac{\rt'^2}{N}\Big)\,,
\qquad \rt'=\frac{r'\sin\theta+r\cos\theta}{L}\,,
\label{eq:sph-reduced}
\end{equation}
with no conserved momentum: a shooting problem from a regular cap at
$\theta=0$, exactly as in Sec.~\ref{sec:ball}. Two things differ from the planar case. The
flow parameter $\theta_0\in(0,\pi)$ is compact, {so that the region can
exceed half of the sphere and the homology constraint
\cite{Fursaev:2006ih,Headrick:2007km} brings the horizon into play. And the
surface gravity, the Wald density and the near-horizon growth rate depend on
$\lambda$ through the horizon curvature.}

\paragraph{Regular cap and ground state.}
\label{sec:sph-cap}
\label{sec:sph-ground}
\leavevmode{Both are as in the planar brane. With $\rt=r\sin\theta/L$ in
\eqref{eq:sph-reduced}, the same expansion of the
equation of motion about the pole, with
$r=r_0+\tfrac12c_2\theta^2+\mathcal O(\theta^4)$, gives the same factorization as in
\eqref{eq:b-c2cubic}, and the horizon curvature adds only the term $2\lambda f(r_0)r_0^2$
to the quadratic factor, whose roots are discarded
for the same reasons. The physical cap coefficient
is therefore again \eqref{eq:b-c2}, $c_2=r_0f(r_0)/L^2$ for every $\lambda$,
now with the spherical blackening factor \eqref{eq:sph-metric}. For $m=0$ the
extremal surface anchored on the cap is the totally geodesic
$H^3\subset H^4$,}
\begin{equation}
r\cos\theta=\cos\theta_0\,\sqrt{r^2+L^2\Lt^2}
\quad\Longleftrightarrow\quad
r(\theta)=\frac{L\Lt\,|\cos\theta_0|}{\sqrt{\cos^2\theta-\cos^2\theta_0}}\,,
\label{eq:sph-vacsurface}
\end{equation}
{on $0\le\theta<\theta_0$ for $\theta_0<\pi/2$ and on $\theta_0<\theta\le\pi$ for $\theta_0>\pi/2$. It is the same
surface for the cap $\theta\le\theta_0$ and its complement $\theta\ge\theta_0$, as it must be for a pure state. Like the hemisphere, it is the bifurcation surface of a Killing
horizon, here of the hyperbolic slicing of global AdS \cite{CHM,HMS}, and it
remains an exact extremum for every $\lambda$. Its induced metric is $H^3$ of
radius $\Lt$, and a cutoff at $r=r_\epsilon$ is a cutoff at the geodesic
radius $\chi_\epsilon$ of this $H^3$, with
$\sinh^2\chi_\epsilon=(r_\epsilon^2/L^2\Lt^2)\sin^2\theta_0-\cos^2\theta_0$.
In the scheme of Sec.~\ref{sec:review} the ground-state entropy is}
\begin{equation}
{\;\hat S_g\equiv\frac{\GN S_g}{\pi}=\Lt^3\Big[
\big(1+2\lambda\finf\big)\frac{\sinh2\chi_\epsilon}{4}
-\big(1-6\lambda\finf\big)\frac{\chi_\epsilon}{2}\Big]\,.}
\label{eq:sph-Sg}
\end{equation}
{Its expansion is \eqref{eq:b-Sgexp} with $R\to\sin\theta_0$,
$\epsilon=\Lt L/r_\epsilon$ and the finite term multiplied by
$\cos2\theta_0$.}

\paragraph{Horizon-hugging solution and the $\lambda$-dressed log law.}
\label{sec:sph-IR}
We describe the surface near the horizon by
$\eta(\theta)\equiv\sqrt{r(\theta)-r_h}$, the square root of its coordinate
distance from the horizon. Substituting
$r=r_h+\eta(\theta)^2$ and
$f=f'(r_h)(r-r_h)+\tfrac12f''(r_h)(r-r_h)^2+\dots$ into the Euler--Lagrange
equation of \eqref{eq:sph-reduced} and expanding in powers of $r-r_h$, the leading order is
\emph{linear} in $\eta$,
\begin{equation}
\eta''+2\cot\theta\,\eta'=\Big(\tilde\kappa^2+1\Big)\eta\,,\qquad
\tilde\kappa^2\equiv\frac{3r_hf'(r_h)}{2L^2}-1
=\frac{3r_h^2\,(2r_h^2+L^4)}{L^4\,(r_h^2+2\lambda L^4)}-1\,,
\label{eq:sph-linear}
\end{equation}
the common factor $(r_h^2+2\lambda L^4)$ produced by the JM terms dropping
out; for the planar ball ($\rt=r\rho/L$) one finds $2/\rho$ in place of
$2\cot\theta$, with the same right-hand side $\big[3r_hf'(r_h)/(2L^2)\big]\eta$.
The solution regular at the pole is elementary,
$\eta\propto\sinh(\tilde\kappa\theta)/\sin\theta$, hence
\begin{equation}
{\;r-r_h=(r_0-r_h)\left[\frac{\sinh\tilde\kappa\theta}
{\tilde\kappa\sin\theta}\right]^2\,.}
\label{eq:sph-hug}
\end{equation}
{Here $\tilde\kappa$ is the exponential growth rate of $\eta$; at $\lambda=0$, \eqref{eq:sph-linear} and
\eqref{eq:sph-hug} agree with the near-horizon analysis of \cite{HMRT}.\footnote{A linearization in $r-r_h$
itself, with $r'^2/f$ neglected \cite{Freivogel:2014lja,CMP}, gives instead
$r-r_h\propto\sinh(\gamma\theta)/(\gamma\sin\theta)$ with $\gamma^2=2\tilde\kappa^2+1$. On the hugging profile
$r'^2/f$ is of the same order as $r-r_h$, so that the consistent variable is $\eta=\sqrt{r-r_h}$; the
profile \eqref{eq:sph-hug} agrees with our numerical surfaces.} The JM terms enter \eqref{eq:sph-linear} only through $f'(r_h)$. For
$r_h\gg L$, $\tilde\kappa\to\sqrt6\,r_h/L^2$ and \eqref{eq:sph-hug} reduces to
the planar profile \eqref{eq:b-hugging} under $\theta\leftrightarrow\rho$.}
The surface leaves the horizon at the angle $\theta_x$ where
$r-r_h$ becomes of order $r_h$, so from \eqref{eq:sph-hug}
\begin{equation}
2\tilde\kappa\,\theta_x-2\log\sin\theta_x\simeq-\log\Big(1-\frac{r_h}{r_0}\Big)
+\mathrm{const}\,,\qquad
\frac{\dd\theta_x}{\dd\big[-\log(1-r_h/r_0)\big]}\simeq\frac{1}{2\tilde\kappa-2\cot\theta_x}\,,
\label{eq:sph-log}
\end{equation}
the analogue of \eqref{eq:b-log}. We call it the $\lambda$-dressed log law: in the planar limit the slope is the
$\lambda$-independent $L^2/(2\sqrt6\,r_h)$, whereas at finite $r_h/L$ it is dressed
by $\lambda$ through $f'(r_h)$. The dressing is large for small
black holes ($\tilde\kappa=2.57$--$3.71$ across the window at $r_h=L$)
and shrinks like $L^4/r_h^2$. {The anchoring angle $\theta_0$ exceeds $\theta_x$ by the angular width of the wall, which is of order $L^2/r_h$ and varies along the family, so that \eqref{eq:sph-log} holds with $\theta_x\to\theta_0$ only for large black holes.}

\paragraph{Thermal term: the Wald cap.} On the horizon-hugging part of the surface,
$r\simeq r_h$ for $\theta\le\theta_x$, {the JM density, with the total derivative of
\eqref{eq:identity-general} included, is}
exactly the Wald density times the cap measure,
$(r_h/L)^3\sin^2\theta\,(1+6\lambda L^4/r_h^2)$. The IR entanglement
entropy is therefore thermalized from the pole outwards with the
\emph{Wald}, not the area, entropy density:
\begin{equation}
\hat S_E\big|_{\rm hug}\simeq\hat S_W(\theta_x)\equiv
\frac{r_h^3}{2L^3}\Big(1+\frac{6\lambda L^4}{r_h^2}\Big)
\Big(\theta_x-\tfrac12\sin2\theta_x\Big)\,,
\label{eq:sph-wald}
\end{equation}
where the subscript $W$ stands for Wald: ${\hat S_W\equiv\GN S_W/\pi}$, and
$S_W(\theta_x)$ is the Wald entropy of the cap ${\theta\le\theta_x}$ of the
horizon, i.e.\ the fraction $(\theta_x-\tfrac12\sin2\theta_x)/\pi$ of the
thermal entropy \eqref{eq:sph-Sth}; $|_{\rm hug}$ denotes the contribution of
the horizon-hugging part of the surface. $\hat S_W$
reproduces the planar volume law $(r_h\theta_x/L)^3/3$ for small caps {of large black holes, where the Wald factor tends to one}. {The
leading IR term is now $\lambda$-dependent, but only through the Wald entropy
of the dual thermal state, as it must.} Here the total
derivative of \eqref{eq:identity-general} is counted on the hugging part. In the scheme
of Sec.~\ref{sec:review}, which drops it, the hugging part carries in addition
$2\lambda Lr_h\sin2\theta_x$, of the order of the $\hat\beta_1$ term below, and
the wall the opposite amount; only this split, not the total, depends
on the scheme.

\begin{figure}[t]
\centering
\includegraphics[width=0.49\textwidth]{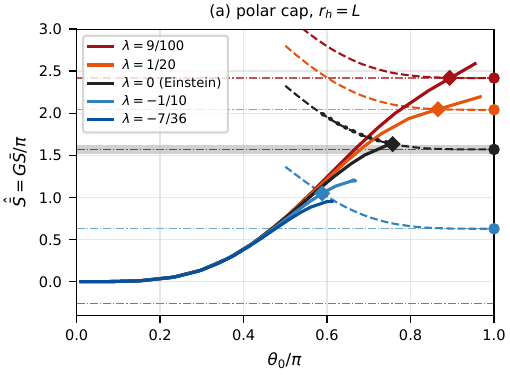}\hfill
\includegraphics[width=0.49\textwidth]{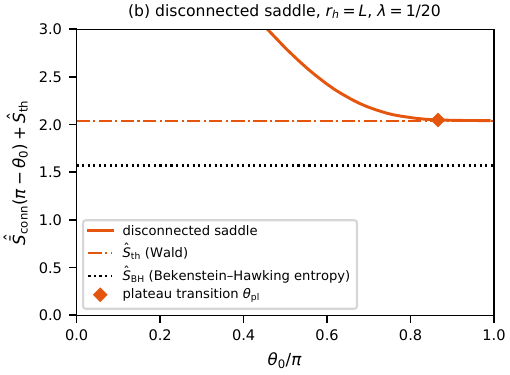}
\caption{(a) Renormalized entropy of the polar cap,
$\hat\Sbar\equiv\GN\Sbar/\pi$ with $\Sbar=S_E-S_g$, at $r_h=L$. Solid:
connected saddle $\hat\Sbar_{\rm conn}(\theta_0)$ from the shooting; dashed:
disconnected saddle $\hat\Sbar_{\rm conn}(\pi-\theta_0)+\hat S_{\rm th}$,
constructed from the solid curves by complementarity; dotted: folded
(non-minimal) continuation of the connected family, visible for $\lambda=0$, where it runs along the dashed
curve (for $\lambda<0$ it ends just after the fold); diamonds: plateau
transition $\theta_{\rm pl}$. Dash-dotted lines and dots: Wald entropy
$\hat S_{\rm th}(\lambda)=(1+6\lambda L^4/r_h^2)\,\hat S_{\rm BH}$ of the
black hole; gray band: its Bekenstein--Hawking entropy
$\hat S_{\rm BH}=\pi r_h^3/(2L^3)$, the same for every $\lambda$, which coincides with the
Wald entropy for $\lambda=0$. For $\lambda=-7/36$ the
Wald entropy is negative at this horizon radius and no disconnected saddle
is drawn.
(b) The disconnected saddle at $r_h=L$ and $\lambda=1/20$, which is the entropy only on the plateau,
$\theta_0\ge\theta_{\rm pl}$ (diamond), and for $\theta_0\to\pi$ approaches the Wald entropy $\hat S_{\rm th}$ (dash-dotted) and not the Bekenstein--Hawking entropy $\hat S_{\rm BH}$ (dotted).}
\label{fig:cap-sbar}
\end{figure}

\paragraph{Entanglement plateau.}
\label{sec:sph-plateau}
For a region larger than half of the sphere the JM prescription has two
competing saddles obeying the homology constraint \cite{HMRT}: the
connected surface anchored at $\theta_0$, and the union of the connected
surface of the complementary cap $\pi-\theta_0$ with the horizon. Since the
vacuum surface \eqref{eq:sph-vacsurface} is the same for a cap and its
complement, $S_g(\theta_0)=S_g(\pi-\theta_0)$ and the renormalized entropy
of the thermal state is
\begin{equation}
\hat\Sbar(\theta_0)=\min\Big\{\hat\Sbar_{\rm conn}(\theta_0)\,,\;
\hat\Sbar_{\rm conn}(\pi-\theta_0)+\hat S_{\rm th}\Big\}\,,
\label{eq:sph-plateau}
\end{equation}
where $\hat\Sbar_{\rm conn}$ is the renormalized entropy of the connected surface and the Wald entropy \eqref{eq:sph-Sth} is the homology term. As in the Einstein case \cite{HMRT}, we assume that the entropy is given by the minimal one among the extremal JM saddles that obey the homology constraint. For $\lambda\neq0$ the JM functional is in general not bounded from below, because the intrinsic-curvature term can be negative, so this selection rule is an input and not a theorem {(additional extremal surfaces of the JM functional in black-hole backgrounds, and conditions that exclude them, were discussed in \cite{Erdmenger:2014tba})}. The second
saddle saturates the Araki--Lieb inequality \cite{Araki:1970ba}, $S(\theta_0)-S(\pi-\theta_0)
=S_{\rm th}$: an \emph{entanglement plateau} for $\theta_0\ge\theta_{\rm pl}$.
{The plateau and the fold of the connected family, the maximum of its
anchoring angle, are known from
Schwarzschild--AdS \cite{HMRT}, and the growth of the plateau angle with $\lambda$ in the spherical GB
black hole, with the same homology term, was found in \cite{CMP}. In our scan the plateau angle grows
monotonically with $\lambda$, in agreement with \cite{CMP}, and with
$r_h/L$:} the GB
coupling delays ($\lambda>0$) or advances ($\lambda<0$) the plateau, in the
same direction in which it increases or decreases $a_{UV}$ and the magnitudes of $a_0$ and
$\hat\beta_2$ in Sec.~\ref{sec:planar}. {For $\lambda\le0$, and for small positive couplings ($\lambda\lesssim0.0094$
at $r_h=L$ and $\lambda\lesssim0.011$ at $r_h=3L$), the anchoring angle of the
connected family reaches a maximum beyond $\theta_{\rm pl}$ and then
decreases. The folded surfaces (dotted in Fig.~\ref{fig:cap-sbar}(a)) are
never minimal; they approach the disconnected saddle, and for $\lambda<0$ they end shortly after the fold, when $\partial^2\mathcal L/\partial r'^2$ vanishes at a point of the surface. The fold angle also grows with $\lambda$. For $\lambda=1/20$ and $9/100$ we find no fold at $r_h=L$, $3L$ and
$10L$: the connected surface reaches $\theta_0\to\pi$ through a thin tube
around the antipodal axis, which has a finite JM cost $2\lambda L^2$ per unit
length, so that it is far from minimal there.}

\paragraph{Numerical results.}
\label{sec:sph-numerics}
We set $L=1$, take $r_h\in\{1,3,10\}$, and measure entropies in units of
$\pi/\GN$, $\hat\Sbar(\theta_0)\equiv\GN\Sbar(\theta_0)/\pi$. The connected surfaces are shot from the regular cap \eqref{eq:b-c2} and, deep in the horizon-hugging regime, from the exact linear solution \eqref{eq:sph-hug}. The UV divergence is removed with the asymptotic density of \eqref{eq:sph-Sg}, and its finite remainder is added in closed form. Shooting in the $m=0$ geometry reproduces the exact vacuum surface and $\hat\Sbar=0$. The scan (Fig.~\ref{fig:cap-sbar}(a)) establishes:
\begin{itemize}
\item[(i)] \emph{First correction: the single-wall relation.} By the single-wall relation we mean $\hat\beta_2=\tfrac12\hat a_0$ of Sec.~\ref{sec:b-numerics}: the coefficient of the area term is the contribution of a single wall, half of the constant of the strip, which has two walls. For the large black hole $r_h=10L$, the connected $\hat\Sbar$ tracks the Wald cap entropy \eqref{eq:sph-wald} up to the wall terms of the planar ball \eqref{eq:b-wall} with $R\to r_h\sin\theta_0$, $\hat\Sbar-\hat S_W(\theta_0)\simeq\hat\beta_2^{\rm cap}\,r_h^2\sin^2\theta_0+\hat\beta_1\,r_h\sin\theta_0\cos\theta_0+\tfrac{\Lt^3}{2}(1-6\lambda\finf)\log(2r_h\sin\theta_0)+\dots$, with $\cos\theta_0$ the extrinsic curvature of the entangling sphere on $S^3$ relative to flat space. At the equator the linear term vanishes, and the area coefficient obeys the planar single-wall relation, $\hat\beta_2^{\rm cap}=\tfrac12\hat a_0$, within about $2\%$ across the window; the agreement degrades strongly without the logarithm. Away from the equator the linear coefficient agrees with the planar $\hat\beta_1$ within $0.5\%$.
\item[(ii)] \emph{$\lambda$-dressed log law.} By the $\lambda$-dressed log law we mean \eqref{eq:sph-log}: the angle $\theta_x$ at which the surface leaves the horizon grows logarithmically as $r_0\to r_h$, with a slope set by $\tilde\kappa$, which depends on $\lambda$ through $f'(r_h)$. For the large black hole $r_h=10L$, plotted against $-\log(1-r_h/r_0)$, the combination $2\tilde\kappa\theta_0-2\log\sin\theta_0$ of \eqref{eq:sph-log} collapses for all $\lambda$ onto a line of unit slope (least-squares slopes $0.993$--$0.998$ for $\pi/4\le\theta_0\le4\pi/5$). The collapse is lost for smaller black holes, as expected from the width of the wall{: the slope is $0.92$--$0.98$ at $r_h=3L$ and $0.64$--$0.86$ at $r_h=L$, where for $\lambda\le0$ the fit stops short of the fold. There the bare slope of $\theta_0$ differs by about a factor of two across the window,} so that the surface gravity is directly visible in the entanglement entropy.
\item[(iii)] \emph{Plateau and IR limit.} The plateau angle grows with $\lambda$, and it moves toward $\pi$ as the black hole grows and the horizon becomes locally planar. For $\theta_0\to\pi$ the region becomes the whole $S^3$, and {on the plateau}
$\hat\Sbar(\theta_0)=\hat\Sbar_{\rm conn}(\pi-\theta_0)+\hat S_{\rm th}
\to\hat S_{\rm th}$, because the renormalized entropy of the shrinking
complementary cap vanishes. This limit is the Wald entropy
\eqref{eq:sph-Sth}, since the homology term is the JM functional of the
horizon \cite{JKM}{, and not the Bekenstein--Hawking entropy, which does not depend on $\lambda$ (dots and gray band in Fig.~\ref{fig:cap-sbar}(a), and Fig.~\ref{fig:cap-sbar}(b) for $\lambda=1/20$).} The relative difference between the two entropies, $6\lambda L^4/r_h^2$, disappears for large black holes.
\end{itemize}

\section{Strip geometry in the hyperbolic Gauss--Bonnet brane: a structural observation}
\label{sec:hyper}
\label{sec:hyp-setup}
This section differs in character from the previous ones. On $\mathbb R\times H^3$ the ratio of the entangling area to the volume of a large region does not vanish \cite{Swingle:2013hga}: for compact regions of the unit $H^3$ it is bounded below by the Cheeger constant \cite{Cheeger}, the infimum of this ratio, which is $2$ \cite{Yau}, and for the equidistant strip studied below it tends to $2$, although at finite width it dips to $1.67$, because the regulated transverse faces are not counted. Therefore the part of the entropy proportional to the area of the wall cannot be neglected against the thermal part, and we present the result as a structural property of the hyperbolic boundary and not as a failure of the flow. Three points should be kept in mind. First, the coefficient of the term linear in the width is thermal, and it is the only part that does not depend on the wall. Second, a finite counterterm proportional to the area of the entangling surface shifts the wall coefficient, so that the ratio of the entropy to the thermal entropy depends on the scheme if only the divergence is subtracted. Third, the reference state $m=0$, the Casini--Huerta--Myers (CHM) state \cite{CHM}, is the conformal image of the vacuum of the flat CFT, and on $\mathbb R\times H^3$ it is a thermal state with $T=1/2\pi$. The counterterm is the same in both states and cancels in the CHM-subtracted entropy, which therefore measures the excess over this thermal state and is the scheme-independent quantity.

For $k=-1$ the Cai solution \eqref{eq:cai-general} is
\begin{equation}
\dd s^2=-f\,\dd t^2+\frac{\dd r^2}{f}
+\frac{r^2}{L^2}\Big(\dd u^2+\cosh^2\!u\,\dd H_2^2\Big)\,,\qquad
f=-L^2+\frac{r^2}{L^2}\,\frac{2X}{1+\sqrt{1-4\lambda X}}\,,
\label{eq:hyp-metric}
\end{equation}
where $X=1-mL^2/r^4$ as before, $\dd H_2^2$ is the unit hyperbolic plane and $u$ is the signed
geodesic distance from a totally geodesic $H^2\subset H^3$; the dual CFT$_4$
lives on $\mathbb R\times H^3$. The horizon data follow from
\eqref{eq:sph-horizon} upon $L^4\to-L^4$ in the terms linear in $L^4$, with
$\lambda L^8$ unchanged:
\begin{equation}
m=\frac{r_h^4-L^4r_h^2+\lambda L^8}{L^2}\,,\qquad
f'(r_h)=\frac{2r_h\,(2r_h^2-L^4)}{L^2\,(r_h^2-2\lambda L^4)}\,,
\label{eq:hyp-horizon}
\end{equation}
and the Wald entropy density $s_W$, the Wald entropy per unit coordinate
volume of the horizon
$H^3$ (radius $r_h/L$, intrinsic curvature $-6L^2/r_h^2$), is
\cite{Cai,Hung:2011nu}
\begin{equation}
s_W=\frac{1}{4\GN}\Big(\frac{r_h}{L}\Big)^3\Big(1-\frac{6\lambda L^4}{r_h^2}\Big)\,,
\label{eq:hyp-sW}
\end{equation}
now with the curvature correction of the opposite sign to \eqref{eq:sph-Sth}.
The Wald entropy of a region of the horizon of coordinate volume $V$ is
$S_W=s_WV$; in \eqref{eq:sph-wald} $V=2\pi(\theta_x-\tfrac12\sin2\theta_x)$ was
the volume of the cap, with the density of the spherical horizon.
The corresponding Bekenstein--Hawking (area) density is
$s_{\rm BH}\equiv\frac{1}{4\GN}(r_h/L)^3$, so that
$s_W=(1-6\lambda L^4/r_h^2)\,s_{\rm BH}$.
Three features distinguish the $k=-1$ solutions from those with $k=0,1$
\cite{Cai,Hung:2011nu,Emparan:1999gf,Birmingham:1998nr}. (i) The \emph{massless hyperbolic black hole}
$m=0$, $f=-L^2+\finf r^2/L^2$, is pure AdS in hyperbolic slicing
\cite{Emparan:1999gf,Hung:2011nu,Clunan:2004tb}, but its horizon at $r_h=L\Lt$, where $f'(r_h)=2L/\Lt$, has
$T=1/2\pi$ in the boundary frame $\tau=\sqrt\finf\,t$: this is the CHM geometry \cite{CHM}, the
conformal image of the Minkowski vacuum of the CFT$_4$, a thermal state on $\mathbb R\times H^3$,
and the natural reference state. (ii) Negative masses are allowed
down to the extremal solution $f'(r_h)=0$, which sits at the
$\lambda$-independent radius $r_h=L^2/\sqrt2$ with
$m=L^6(\lambda-\tfrac14)<0$; between this radius and $L\Lt$ the
black hole is colder than the CHM state. (iii) The relative GB correction to $s_W$, $-6\lambda L^4/r_h^2$,
is negative for $\lambda>0$ and vanishes only as $L^4/r_h^2$; for $\lambda>1/12$, $s_W$ itself is negative
for $L^4/2<r_h^2<6\lambda L^4$ ($0.5<r_h^2/L^4<0.54$ at $\lambda=9/100$), the analogue of the pathology noted
after \eqref{eq:sph-Sth} \cite{Clunan:2004tb}.

The natural ``strip'' of width $\ell$ is the region between two equidistant surfaces, which are totally
umbilic \cite{Cartan},
\begin{equation}
-\frac{\ell}{2}\le u\le\frac{\ell}{2}\,,
\qquad\text{transverse }H^2\text{ of regulated area }V_{H_2}\,,
\label{eq:hyp-region}
\end{equation}
whose volume $V(\ell)$ and boundary area $A(\ell)$ grow at the same rate,
\begin{equation}
\begin{aligned}
V(\ell)&=V_{H_2}\int_{-\ell/2}^{\ell/2}\cosh^2\!u\,\dd u
=V_{H_2}\,\frac{\ell+\sinh\ell}{2}\,,\\
A(\ell)&=2V_{H_2}\cosh^2\frac{\ell}{2}\,,\qquad
\frac{A}{V}\to2\quad(\ell\to\infty)\,,
\end{aligned}
\label{eq:hyp-VA}
\end{equation}
in contrast to the flat strip, where $A/V=2/\ell\to0$. For the surface
$r=r(u)$ the induced metric is an $H^2$-warped product,
$N^2\dd u^2+\rt^{\,2}\dd H_2^2$ with $N^2=r^2/L^2+r'^2/f$ and $\rt=r\cosh u/L$, and the reduction
identity \eqref{eq:identity-general} now has $R_\gamma=-2$:
\begin{equation}
S_E=\frac{V_{H_2}}{4\GN}\int\dd u\,\mathcal L\,,\qquad
\mathcal L=\rt^{\,2}N+2\lambda L^2\Big({-N}+\frac{\rt'^2}{N}\Big)\,,
\label{eq:hyp-reduced}
\end{equation}
with $\rt'=(r'\cosh u+r\sinh u)/L$ and the sign of the fibre-curvature
term flipped relative to \eqref{eq:b-reduced}. As in Sec.~\ref{sec:sphere}, $\mathcal L$ depends
on $u$ explicitly, so there is no conserved momentum and the problem is a
shooting problem; reflection symmetry puts the turning point at $u=0$.

\paragraph{Turning point.} Unlike the poles of the ball and the cap, $u=0$
is a regular point of \eqref{eq:hyp-reduced}: for the strips the fibre does not
vanish at the turning point ($\rt(0)=r_0/L\neq0$), and the
Euler--Lagrange equation evaluated at $u=0$ with $r'(0)=0$ is linear in
$r''(0)$, which it therefore fixes algebraically:
\begin{equation}
r''(0)=\frac{3r_0f(r_0)}{L^2}\;
\frac{1+2k\lambda L^4/r_0^2}{1+2k\lambda L^4/r_0^2+2F(r_0)}\,,\qquad k=-1\,,
\label{eq:hyp-c2}
\end{equation}
with $F=2\lambda L^2f/r^2$ as in \eqref{eq:finf}. It holds for both strips, with $\rt=r/L$
and $\rt=r\cosh u/L$ for $k=0,-1$, and for $k=+1$ it holds for a band around the equator of $S^3$, with
$\rt=r\cos u/L$, but not for the polar cap, whose fibre vanishes at the pole. The numerical shooting code recovers this value of $r''(0)$
to $10^{-10}$ from the equation of motion at $u\to0$. For $k=0$ this is the
planar-strip value $3r_0f(r_0)/\{L^2[1+2F(r_0)]\}$ implied by
the cubic \eqref{eq:s-cubic}. In contrast to the ball and cap, the strip
turning-point coefficient is \emph{not} $\lambda$-exact --- the
$\lambda$-exactness of \eqref{eq:b-c2} is a property
of the vanishing fibre at the axis --- but the horizon curvature enters only
through the combination $1+2k\lambda L^4/r_0^2$.

\paragraph{Reference state and renormalized entropy.} The CHM state $m=0$
has a horizon with entropy density $s_W^{(0)}=\frac{1}{4\GN}
\Lt^3(1-6\lambda\finf)$, so its extremal surfaces must be shot numerically
as well (there is no analogue of \eqref{eq:s-ellgs} or
\eqref{eq:sph-vacsurface}), and the renormalized entropy
$\Sbar(\ell)=S_E(\ell;m)-S_E(\ell;0)$, with $m$ the mass parameter, measures the excited state relative
to the conformal vacuum on $\mathbb R\times H^3$. Its IR thermal term is the
\emph{difference} of Wald densities, $\Delta s_W=s_W-s_W^{(0)}$, negative
for the negative-mass solutions. For comparison we also use the difference
of Bekenstein--Hawking densities,
$\Delta s_{\rm BH}=\frac{1}{4\GN}\big[(r_h/L)^3-\Lt^3\big]$, which coincides with
$\Delta s_W$ only for $\lambda=0$.
We also quote the divergence-only
subtraction $S_E^{\rm fin}$, defined by removing from $S_E$ the universal
divergent density
\begin{equation}
\frac{\dd S_{\rm div}}{\dd r}=\frac{V_{H_2}}{4\GN}\Big[
(1+2\lambda\finf)\frac{\Lt}{L^2}\cosh^2\frac{\ell}{2}\;r
+\frac{(1-6\lambda\finf)\Lt^3}{2\,r}\Big]
\label{eq:hyp-D}
\end{equation}
per wall, obtained from the near-boundary expansion
$u(r)=\pm\big[\tfrac{\ell}{2}-\tfrac{L^4\tanh(\ell/2)}{2\finf r^2}+\dots\big]$
of any surface anchored on the two $H^2$'s;
both the area term and the logarithm are state independent, and the
logarithm has the \emph{opposite sign} to the $S^2$ case
\eqref{eq:b-Sgexp}, as it must: for the umbilic walls only the $A$-type
anomaly contributes \cite{Solodukhin:2008dh}, $\propto\int\!\dd^2x\sqrt\gamma\,R_\gamma=-2V_{H_2}$ per wall
instead of $+8\pi$ for a sphere, and it is $\ell$-independent.

\paragraph{Horizon-hugging solution, $\lambda$-dressed log law and the
extremal limit.}
\label{sec:hyp-IR}

The near-horizon linearization proceeds as in Sec.~\ref{sec:sph-IR}. For the hyperbolic strip ($\rt=r\cosh u/L$, $R_\gamma=-2$) the same substitution, $r=r_h+\eta(u)^2$ with $\eta$ defined as there, gives, exactly as in
\eqref{eq:sph-linear},
\begin{equation}
\eta''+2\tanh u\,\eta'=\Big(\tilde\kappa^2-1\Big)\eta\,,\qquad
\tilde\kappa^2\equiv\frac{3r_hf'(r_h)}{2L^2}+1
=\frac{3r_h^2\,(2r_h^2-L^4)}{L^4\,(r_h^2-2\lambda L^4)}+1\,,
\label{eq:hyp-linear}
\end{equation}
the JM terms again entering only through $f'(r_h)$. The even solution is
$\eta\propto\cosh(\tilde\kappa u)/\cosh u$, hence
\begin{equation}
{\;r-r_h=(r_0-r_h)\left[\frac{\cosh\tilde\kappa u}{\cosh u}\right]^2\;}
\label{eq:hyp-hug}
\end{equation}
--- the hyperbolic counterpart of \eqref{eq:sph-hug}, with $\sinh(\tilde\kappa\theta)/(\tilde\kappa\sin\theta)$,
fixed by regularity at the pole, replaced by $\cosh(\tilde\kappa u)/\cosh u$, fixed by the reflection
symmetry $u\to-u$, and with
$\tilde\kappa^2=3r_hf'(r_h)/(2L^2)-k$ in both cases. Because the transverse $H^2$ grows
like $\cosh^2u$ while the perturbation grows like $\cosh^2\tilde\kappa u$, the
departure from the horizon is governed by $\tilde\kappa-1$:
\begin{equation}
\tilde\kappa\,\ell-2\log\cosh\frac{\ell}{2}\simeq-\log\Big(1-\frac{r_h}{r_0}\Big)+\mathrm{const}\,,
\qquad
\frac{\dd\ell}{\dd[-\log(1-r_h/r_0)]}\to\frac{1}{\tilde\kappa-1}\,.
\label{eq:hyp-log}
\end{equation}
Three regimes follow from \eqref{eq:hyp-horizon}. For the CHM state,
$r_h=L\Lt$, one finds $\tilde\kappa=2$ for \emph{every} $\lambda$: the
massless hyperbolic black hole approaches its horizon with the universal
slope $\ell\simeq-\log(1-r_h/r_0)$. For large black holes,
$\tilde\kappa\to\sqrt6\,r_h/L^2$ and \eqref{eq:hyp-log} reduces to the
planar law \eqref{eq:s-log} with the $\lambda$-dressing of the surface
gravity, $\tilde\kappa^2=6r_h^2/L^4+12\lambda-2+\mathcal O(L^4/r_h^2)$ at large
$r_h$ (for the spherical case \eqref{eq:sph-linear} the same expansion gives
$6r_h^2/L^4-12\lambda+2$). And towards the extremal solution $f'(r_h)\to0$, $\tilde\kappa\to1$
and the slope diverges: the logarithmic approach degenerates, as for extremal charged black holes, where it
becomes a power law \cite{KuPe}; the surface
lingers near the horizon for arbitrarily wide strips, and the RG flow to
thermal entropy stalls in the $T\to0$ throat.

\paragraph{Wald density and the wall contribution.} On the
horizon-hugging part, $r\simeq r_h$, the bulk-reduced density is
$(r_h/L)^3\cosh^2u+2\lambda Lr_h(\sinh^2u-1)$ and the total derivative adds
$-4\lambda Lr_h\cosh2u$, so the JM density is again the Wald density
\eqref{eq:hyp-sW} times the volume measure $\cosh^2u$: the strip
thermalizes to the Wald entropy of its own black hole, $S_E|_{\rm hug}\simeq
s_WV(\ell)$, with the same assignment of the total derivative as on $S^3$. On $H^3$, however, the wall contribution is not subleading.
With $\beta_w$ the wall coefficient, the entropy of the walls per unit
coordinate area $A$ (the counterpart of $\hat\beta_2$ of
the ball, Sec.~\ref{sec:b-numerics}), with $4\GN\beta_w\to\tfrac12\hat a_0\,r_h^2/L$ for $r_h\gg L$,
\begin{equation}
S_E^{\rm fin}(\ell)\simeq s_W\,V(\ell)+\beta_w\,A(\ell)+\dots
\qquad\Longrightarrow\qquad
\frac{S_E^{\rm fin}}{s_WV}\;\xrightarrow[\ell\to\infty]{}\;1+\frac{2\beta_w}{s_W}\neq1\,,
\label{eq:hyp-incomplete}
\end{equation}
because $A/V\to2$ by \eqref{eq:hyp-VA}: the statement of \cite{KP} that the IR
entanglement entropy \emph{is} the thermal entropy holds on $H^3$ only for
the coefficient of the term linear in $\ell$ (the ``$\ell/2$'' in $V$),
while the exponentially growing part mixes the volume and the wall. The
same holds for the CHM-subtracted $\Sbar$, with $s_W$ and $\beta_w$ replaced
by their differences $\Delta s_W$ and $\Delta\beta_w$ between the two states. This is the new hyperbolic regime at $\ell\gtrsim1$; for $\ell\ll1$ everything reduces to the
planar strip of Sec.~\ref{sec:strip}, including
$S_E^{\rm fin}\simeq-a_{UV}/\ell^2$, with $\Lp^2\to V_{H_2}$, at small $\ell$.
For the equidistant strip, the ratio in \eqref{eq:hyp-incomplete} depends on the scheme through the finite counterterm, and only its CHM-subtracted form is meaningful.

\paragraph{Numerical results.}
\label{sec:hyp-numerics}

We set $L=1$ and measure entropies in units of $V_{H_2}/4\GN$, the
prefactor of \eqref{eq:hyp-reduced}, denoting the rescaled quantities by a hat,
\begin{equation}
\hat\Sbar(\ell)\;\equiv\;\frac{4\GN}{V_{H_2}}\,\Sbar(\ell)
=\frac{4\GN}{V_{H_2}}\Big[S_E(\ell;m)-S_E(\ell;0)\Big]\,,
\label{eq:hyp-hat}
\end{equation}
and likewise $\hat S_E^{\rm fin}$, with $\hat s_W\equiv4\GN s_W$,
$\hat s_{\rm BH}\equiv4\GN s_{\rm BH}$ and $\hat\beta_w\equiv4\GN\beta_w$ for
the densities. We shoot black holes from a cold negative-mass solution above the extremal radius, through the CHM reference $m=0$, to large black holes, which are reached only in the IR by shooting from the near-horizon solution \eqref{eq:hyp-hug}. The divergence-only
$\hat S_E^{\rm fin}$ and the CHM-subtracted $\hat\Sbar$ are fitted for
$6\le\ell\le14$ to $b_1e^{\ell}+b_2\ell+b_3+b_4e^{-\ell}$ with fit constants $b_1,\dots,b_4$, the form dictated
by \eqref{eq:hyp-VA} and \eqref{eq:hyp-incomplete}: $b_2=\tfrac12\hat s_W$ isolates the thermal term,
$b_1=\tfrac14\hat s_W+\tfrac12\hat\beta_w$ then gives the wall coefficient (for $\hat\Sbar$ with $\Delta\hat s_W$ and $\Delta\hat\beta_w$), and $b_3$, $b_4$ are not needed below. {A further term $b_5e^{-(\tilde\kappa-1)\ell}$, with one more constant $b_5$, comes from the turning point, which approaches the horizon as $e^{-(\tilde\kappa-1)\ell}$ by \eqref{eq:hyp-log}. It is negligible for $r_h\ge1.5L$, but for the solutions colder than the CHM state, $\tilde\kappa<2$, it decays more slowly than $e^{-\ell}$ and has to be included in the fit.} Because a
finite local counterterm proportional to the area of the entangling
surface is scheme dependent, $\hat\beta_w$ itself is defined only up to an
$r_h$-independent constant; its $r_h$-dependence, and the CHM-subtracted
$\Delta\hat\beta_w$, are unambiguous.

The numerical analysis establishes:
\begin{itemize}
\item[(i)] \emph{Thermal Wald term.} {For $r_h=1.5L$ and $3L$} the coefficient of the term linear in $\ell$ is $b_2=\tfrac12\hat s_W$ to six digits{, and for the CHM state to five}, with the curvature-corrected Wald density \eqref{eq:hyp-sW} and not with the Bekenstein--Hawking density $\hat s_{\rm BH}$. {For the cold solution $r_h=0.8$ ($\tilde\kappa=1.41$ at $\lambda=1/20$) the four-term fit misses $\tfrac12\hat s_W$ by $3$--$5\%$, depending on the weights of the fit. With the term $b_5e^{-(\tilde\kappa-1)\ell}$ the deviation is $4\times10^{-4}$, and the residual decays at the rate $\tilde\kappa-1$.} The strip thermalizes to the Wald entropy of its own horizon, and relative to the CHM state to the difference of Wald entropies, which is negative for the negative-mass solution $r_h=0.8$.
\item[(ii)] \emph{Thermal and wall terms not separated.} The ratio
$\Sbar/[\Delta s_WV(\ell)]$ of the renormalized entropy to the Wald
entropy of the strip saturates not at one but at $1+2\Delta\beta_w/\Delta s_W$. The plateau is about one half at $r_h=1.5L$, it rises toward one with $r_h$, and it approaches one only as $1+\hat a_0L^2/r_h$ for large black holes. {Measured against the Bekenstein--Hawking entropy difference instead, the plateau is again below one for the positive-mass cases studied here. The two normalizations differ by the curvature correction of the horizon.} In contrast to the spherical case, the IR entanglement entropy of the hyperbolic strip therefore approaches neither the Wald nor the Bekenstein--Hawking entropy of the region. The flow to thermal entropy of \cite{KP} holds for the coefficient of $\ell$, while the exponentially growing part is a fixed mixture of Wald and wall entropy.
\item[(iii)] \emph{Single-wall relation.} The wall coefficient of large black holes approaches the planar strip constant, $\hat\beta_w/r_h^2\to\tfrac12\hat a_0(\lambda)$, with corrections of order $L^2/r_h$. {The same planar wall constant therefore governs the leading large-black-hole limit of the flat, spherical and hyperbolic cases studied here.}
\item[(iv)] \emph{Log law.} The combination $\tilde\kappa\ell-2\log\cosh(\ell/2)$ of \eqref{eq:hyp-log} grows with unit slope in $-\log(1-r_h/r_0)$ for all families, so that the bare slope is $1/(\tilde\kappa-1)$. It equals one for the CHM state at every $\lambda$ and becomes steep for the cold solution, where the approach to extremality shows up.
\end{itemize}
\begin{figure}[ht]
\centering
\includegraphics[width=0.98\textwidth]{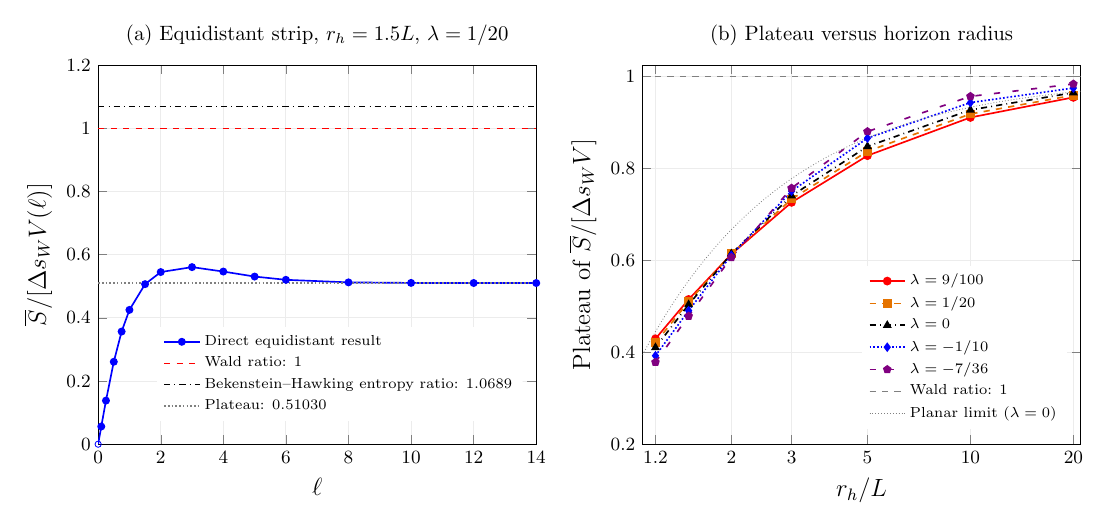}
\caption{{CHM-subtracted entropy of the equidistant strip. (a) The ratio $\Sbar/[\Delta s_W V(\ell)]$ versus width at $r_h=1.5L$ and $\lambda=1/20$, computed directly from \eqref{eq:hyp-reduced}. The dashed line is the Wald ratio one, the dash-dotted line is the area-entropy ratio $\Delta s_{\rm BH}/\Delta s_W\simeq1.0689$, and the dotted line is the large-width plateau $0.51030$. The displayed values use an inverse-cutoff-squared extrapolation from the cutoff radii $r_\epsilon/L=40,80$. (b) The large-width ratio versus horizon radius for five couplings, distinguished by line style and marker: $9/100$ (solid, circles), $1/20$ (dashed, squares), $0$ (dash-dotted, triangles), $-1/10$ (dotted, diamonds), and $-7/36$ (long-dashed, pentagons). Symbols are 35 directly computed points at $r_h/L=1.2,1.5,2,3,5,10,20$ and $\ell=20$, with cutoff extrapolation from $r_\epsilon/L=\max(40,20r_h/L)$ and twice this value. The gray dashed line is one, and the gray dotted curve is the planar estimate $1+\hat a_0(0)L^2/r_h$, with $\hat a_0(0)\simeq-0.666$. Lines connect computed points in both panels.}}
\label{fig:hyp-sbar}
\end{figure}

\paragraph{Dependence on the horizon radius and on the temperature.}
{Figure~\ref{fig:hyp-sbar}(b) uses a direct equidistant-strip computation for each coupling and horizon radius, with the excited and CHM surfaces evaluated independently at the same width and cutoff before subtraction. The ratio rises monotonically with $r_h$ over this scan and approaches the Wald value one for large black holes. At $r_h=1.5L$ and $3L$, respectively, the values are approximately $0.50385$ and $0.74064$ for $\lambda=0$, $0.51030$ and $0.73349$ for $\lambda=1/20$, and $0.49075$ and $0.75095$ for $\lambda=-1/10$. Additional checks at $\lambda=-7/36,9/100$ and $r_h/L=1.2,20$, changing the width to $\ell=16$ and halving the near-horizon starting offset, change the shared-cutoff ratios by less than $2\times10^{-6}$. These are numerical large-width estimates rather than exact limiting values.}

The horizon radius has a direct physical meaning. Above the extremal radius the temperature in the boundary frame, in which the curvature radius of $H^3$ is one,
\begin{equation}
T=\frac{f'(r_h)}{4\pi\sqrt{\finf}}\,,\qquad
\frac{T}{T_{\rm CHM}}=2\pi T\,,\qquad T_{\rm CHM}=\frac1{2\pi}\,,
\label{eq:hyp-T}
\end{equation}
is a monotonic function of $r_h$, and for large black holes $T\simeq r_h/(\pi L^2\sqrt{\finf})$ grows linearly with $r_h$. Therefore $r_h$ is a measure of the temperature, and $2\pi T$ is the ratio of the curvature radius to the thermal length $1/(2\pi T)$. The coupling $\lambda$ changes the relation between $T$ and $r_h$ and the size of the wall coefficient, and the curves in Fig.~\ref{fig:hyp-sbar}(b) cross near $r_h\simeq2L$.

\paragraph{Geometric scope of the equidistant-strip result.}
\label{sec:hyp-orientation}
{For a compact region $\Omega$ of unit-radius $H^3$, the linear isoperimetric inequality gives $A(\partial\Omega)/V(\Omega)\ge2$ \cite{Yau}, and large balls approach this bound, so that the Cheeger constant of $H^3$ is~$2$. The walls-only ratio of the equidistant strip in \eqref{eq:hyp-VA} tends to the same value. At finite width this regulated ratio falls below $2$, for $\ell>1.28$, because the transverse regulator faces are omitted. The nonzero large-width ratio explains why a wall contribution can remain of the same order as the thermal contribution. The numerical plateau and its coupling dependence reported here refer to the equidistant strip; no shape-independent wall coefficient or universal upper bound is inferred from this inequality.}

\paragraph{High-temperature limit.}
{For the equidistant strip, the wall layer has thickness of order $1/T\sim L^2/r_h$. At high temperature this is small compared with the boundary curvature radius, and the large-black-hole expansion approaches the planar thermal ratio as $1+\hat a_0(\lambda)L^2/r_h$. This statement concerns the equidistant-strip family studied above.}

\section{Discussion}
\label{sec:discussion}

We have asked how much of the RG flow of holographic entanglement entropy to thermal entropy found in \cite{KP} remains exact in five-dimensional Gauss--Bonnet gravity, using the Jacobson--Myers functional in the planar, spherical and hyperbolic Cai black holes. The answer is that the structure of the flow survives, and that the GB coupling enters it in a controlled way.

In the planar brane every step of the flow found in Einstein gravity
\cite{KP,Fischler:2012ca,Liu:2013una} survives for every $\lambda$. For the
strip, the first integral and the Hamilton--Jacobi relation
\eqref{eq:s-HJ}, known from holographic RG flows \cite{Myers:2012ed}, give
the vacuum formula
\eqref{eq:s-auv} for $a_{UV}$ and the absence of power-law corrections beyond
$a_{UV}/\ell^2$ in \eqref{eq:s-expansion}. For the ball, the cap
coefficient \eqref{eq:b-c2} and the hemisphere are $\lambda$-exact, and the
single-wall relation \eqref{eq:b-wall}, known for Einstein gravity \cite{GOR,Liu:2013una}, relates the
area-law coefficient of the ball to the IR constant of the strip for every $\lambda$. At fixed horizon
radius the GB coupling affects neither the thermal term nor
the logarithmic approach to the horizon. It enters through the vacuum
subtraction, which sets $a_{UV}$, the measure of the short-distance correlations across the entangling
surface, and through the subleading coefficients $a_0(\lambda)$ of the strip and
$\hat\beta_2(\lambda)$, $\hat\beta_1(\lambda)$ of the ball. These are thermal wall terms: with $r_h$ restored,
$a_0$ and the area term scale as $r_h^2\propto T^2$ and the linear term as $r_h\propto T$, so that they vanish
at $T=0$.

On $S^3$ the extremal surfaces keep this rigid structure
($\lambda$-exact cap coefficient, exact vacuum surface, elementary
horizon-hugging profile); on $H^3$ the horizon-hugging profile is still elementary, but the
turning-point coefficient \eqref{eq:hyp-c2} is not $\lambda$-exact and the reference surfaces have to be
found numerically. On both horizons {the growth rate $\tilde\kappa$ and the logarithmic approach depend on $\lambda$ through $f'(r_h)$. The Wald density has, in addition, the explicit GB curvature correction in \eqref{eq:sph-Sth} and \eqref{eq:hyp-sW}.} The single-wall constant $\tfrac12\hat a_0$ is common to the planar ball, the polar cap and the hyperbolic
strip of large black holes. Two features have no planar counterpart. On
$S^3$ the connected surfaces give way to an entanglement plateau whose
onset angle grows monotonically with $\lambda$ \cite{CMP}, and for $\lambda\le0$ and small positive
$\lambda$ the connected family folds back at a maximal angle before reaching the
antipode, whereas for $\lambda=1/20$ and $9/100$ it reaches the antipode through a thin tube. On $\mathbb R\times H^3$ the entangling surface grows as fast as
the volume, so that the IR entropy is a mixture of Wald and wall entropy. This is a structural property of the hyperbolic boundary and not a failure of the flow. {For the equidistant strip, the ratio $\Sbar/(\Delta s_WV)\to1+2\Delta\beta_w/\Delta s_W$ is scheme independent after the CHM subtraction and approaches one in the large-black-hole limit. The direct equidistant-strip scan confirms this trend across the five sampled couplings without assuming a common wall coefficient for different shapes.} The logarithmic approach to the horizon also degenerates in the extremal limit.

Natural extensions include Lovelock gravity in higher dimensions
\cite{Lovelock:1971yv,deBoer:2009gx,Camanho:2009hu}, where the
JM functional contains further intrinsic-curvature invariants
\cite{JM,HMS,dBKP}, more general
higher-curvature theories, where the entropy functional of \cite{Dong,Camps:2013zua}
also depends on the extrinsic curvature of the surface, and time-dependent
backgrounds \cite{Hubeny:2007xt,Balasubramanian:2010ce,Liu:2013iza}, in which one can follow how the thermalization from the center
proceeds dynamically{; in GB gravity the evolution of the entanglement
entropy after a quench was studied in \cite{Li:2013cja,Caceres:2015bkr}}.

\vspace{0.5cm}

{\bf Acknowledgement}

C.P. was supported by the National Research Foundation of Korea (NRF) grant funded by the Korean government (MSIT) (No. RS-2026-25473667). The research of S.A. was supported in part by the National Research Foundation of Korea (NRF) grant funded by the Korean government (MSIT), Grant No. RS-2024-00449284; by the Sogang University Research Grant No. 202410008.01; and by the Basic Science Research Program of the NRF funded by the Ministry of Education through the Center for Quantum Spacetime (CQUeST), Grant No. RS-2020-NR049598.
\vspace{0.2cm}

{\bf Statement on AI use.}

The numerical analysis presented in this paper was developed with assistance from an AI tool: Claude (Anthropic). AI tools were also used to copy-edit the manuscript. The authors take full responsibility for the content of the paper, including any errors.


\end{document}